\documentclass[lettersize,journal]{IEEEtran}
\IEEEoverridecommandlockouts

\usepackage[table]{xcolor}
\usepackage{amsmath}
\usepackage{amssymb}
\usepackage{amsthm}
\usepackage{tikz}
\usepackage{amsfonts,xspace,comment}
\usepackage{algorithmic}
\usepackage{textcomp}
\usepackage{stfloats}
\usepackage{url}
\usepackage{array}
\usepackage{algorithm}
\usepackage{pifont}

\usepackage{verbatim}
\usepackage{tabularx}
\usepackage{makecell}
\usepackage[colorlinks=true, citecolor=red]{hyperref}

\usepackage{longtable}
\usepackage{booktabs}
\usepackage{multirow}
\usepackage{array}

\def\BibTeX{{\rm B\kern-.05em{\sc i\kern-.025em b}\kern-.08em
    T\kern-.1667em\lower.7ex\hbox{E}\kern-.125emX}}
\usepackage[T1]{fontenc}
\usepackage{pifont}
\usepackage{balance}
\usepackage{array, subfigure}
\usepackage{graphicx}
\usepackage{soul}
\usepackage{multirow}
\usepackage{colortbl}
\usepackage{hhline}
\usepackage{booktabs}
\usepackage{enumitem}
\usepackage{float}
\usepackage{caption}
\usepackage{fancyhdr}
\usepackage{orcidlink}
\usepackage{ragged2e}
\usepackage{orcidlink}
\usepackage{adjustbox}
\usepackage{siunitx}
\usepackage{hyperref}

\definecolor{bertblue}{HTML}{1f77b4}
\definecolor{bartorange}{HTML}{ff7f0e}
\definecolor{electragreen}{HTML}{2ca02c}
\definecolor{gpt2red}{HTML}{d62728}
\definecolor{robertapurple}{HTML}{9467bd}
\definecolor{t5pink}{HTML}{e377c2}

\def\BibTeX{{\rm B\kern-.05em{\sc i\kern-.025em b}\kern-.08em
    T\kern-.1667em\lower.7ex\hbox{E}\kern-.125emX}}

\newcommand*\cibbox[1]{\tikz[baseline=(char.base)]{\node[shape=rectangle,fill=gray!30!white,text=black,inner sep=1.5pt] (char) {#1};}}

\newcommand{\etal}{{\em et al.}\xspace}

\newcommand*\cib[1]{\tikz[baseline=(char.base)]{
                            \node[shape=circle,fill=black,text=white,draw,inner sep=0.3pt] (char) {#1};}}

\newcommand{\BfPara}[1]{{\vspace{0.5ex}\noindent\bf#1.}\xspace}
\newcommand{\BfParaN}[2]{{\vspace{0.5ex}\noindent{\cib{#1} }{\bf#2.}}\xspace}
\newcommand{\UlBfPara}[1]{{\vspace{1ex}\noindent\bf\cibbox{#1.}}\xspace}

\setul{0.8pt}{}
\hypersetup{
	colorlinks=true,
	urlcolor=blue!70!black,
	linkcolor=red!70!black,
	citecolor=purple,
}

\usepackage{CJKutf8}
\usepackage{placeins}
\usepackage{float}
\usepackage{stfloats}

\definecolor{lightblue}{RGB}{144, 238, 144}
\definecolor{lightpink}{RGB}{255, 182, 193}

\definecolor{hmasr}{HTML}{C2185B}  %
\definecolor{hmacc}{HTML}{17A2A2}  %
\definecolor{hmdiag}{HTML}{E0A100} %
\newcommand{\hmcell}[5]{\pgfmathtruncatemacro{\hmp}{max(0,min(50,round(50*((#4)-(#2))/((#3)-(#2)))))}%
  \edef\hmdo{\noexpand\cellcolor{#1!\hmp!white}}\hmdo#5}
\newcommand{\asr}[1]{\hmcell{hmasr}{0}{100}{#1}{#1}}
\newcommand{\acc}[1]{\hmcell{hmacc}{60}{100}{#1}{#1}}
\newcommand{\accb}[1]{\hmcell{hmacc}{60}{100}{#1}{\textbf{#1}}}
\newcommand{\rhoc}[1]{\hmcell{hmdiag}{0}{5}{#1}{#1}}
\newcommand{\cosc}[1]{\hmcell{hmdiag}{0}{0.11}{#1}{$#1$}}
\DeclareRobustCommand{\hmbar}[3]{#2\,\tikz[baseline=-0.6ex]{\shade[left color=white,right color=#1!50!white,draw=black!45,line width=0.2pt] (0,-0.07) rectangle (1.1,0.14);}\,#3}

\usetikzlibrary{positioning,arrows.meta,fit,plotmarks}

\DeclareRobustCommand{\lgd}[3]{\tikz[baseline=-0.6ex]{\definecolor{lc}{HTML}{#1}\draw[lc,line width=0.8pt] (0,0) -- (0.42,0);\path[lc] plot[mark=#2,mark size=1.3pt,mark options={rotate=#3,fill=lc,draw=lc}] coordinates {(0.21,0)};}}
\newcommand{\ours}{{{TrapFL${}$}\xspace}}

\begin{document}
\bstctlcite{IEEEexample:BSTcontrol}%

\title{\ours{}: Targeted Backdoor Attack against NLP-based Differentially Private Federated Learning}

\author{Mujtaba~Nazari$^{*}$~\orcidlink{0009-0003-4731-1789},
        Arslan~Bisharat$^{*}$~\orcidlink{0009-0005-7815-4311},
        Sunayana~Jain~\orcidlink{0009-0006-7796-1266  },
        Shoaib~Hussain~Mohammed~\orcidlink{0009-0006-8060-231X},\\
        Tamer~Abuhmed~\orcidlink{0000-0001-9232-4843},
        Yasin N. Silva~\orcidlink{0000-0003-1852-1683}
        and~Mohammed~Abuhamad~\orcidlink{0000-0002-3368-6024}
        \IEEEcompsocitemizethanks{
        \IEEEcompsocthanksitem $^{*}$Mujtaba~Nazari and Arslan~Bisharat contributed equally to this work.
        \IEEEcompsocthanksitem Mujtaba~Nazari, Arslan~Bisharat, Sunayana~Jain, Shoaib~Hussain~Mohammed, Yasin N. Silva and  Mohammed~Abuhamad are with the Department of Computer Science, Loyola University, Chicago, USA.
        \protect
        (E-mail: mabuhamad@luc.edu).
        Tamer Abuhmed is with the College of Computing and Informatics, Sungkyunkwan University, Suwon, South Korea. \protect
         (E-mail: tamer@skku.edu).}
        }

\IEEEspecialpapernotice{\normalfont\footnotesize This work has been submitted to the IEEE for possible publication. Copyright may be transferred without notice, after which this version may no longer be accessible.}

\maketitle

\begin{abstract}
Federated learning (FL) enables clients to train a shared model without sharing their data: clients send their local updates to a server, which aggregates them into a global update. However, these updates can still leak training data through inference attacks, which motivates differential privacy (DP). Since the server cannot inspect client data, a malicious client can poison its own data so that its local model classifies inputs carrying a trigger as an attacker-chosen label while behaving normally on clean inputs. Its local update then carries this backdoor into the global update. Two views describe how DP affects this backdoor. In the first, DP is a defense, because clipping and noise limit what a malicious update can contribute. In the second, DP hides the attacker, because its noise masks the traces that defense methods look for in each client's update. We investigate both views in NLP-based FL with \ours{}, a targeted data-poisoning attack whose malicious clients follow the privacy mechanism. They append a fixed trigger to some of their texts, relabel them and draw new texts to poison in every round (dynamic poisoning). We attack classifiers built on five frozen pre-trained transformers, with noise added either at the clients (LDP) or at the server after the defense method (CDP), under plain averaging and six defense methods. To explain when the noise suppresses the backdoor, we relate the attack's success to the relative trigger shift: how far the trigger moves the frozen features relative to the separation between class means. We also compare dynamic with static poisoning, which reuses the same texts in every round, for IID and non-IID clients.
\end{abstract}


\section{Introduction}

Text classifiers often rely on sensitive user data, such as the messages people type on their phones~\cite{ramaswamy2019federated}, that cannot be shared for centralized training~\cite{lin2022fednlp}. In FL~\cite{mcmahan2017communication}, each client trains the model on its local data and sends only model updates to a server. The server aggregates them to generate the global update and sends it back to the clients. Both local and global updates leak information about the training data. Inference attacks such as gradient inversion can reconstruct training inputs from them~\cite{zhu2019deep,geiping2020inverting}. Differential privacy (DP)~\cite{dwork2014algorithmic} limits this leakage with a provable guarantee by clipping each contribution and adding Gaussian noise~\cite{abadi2016deep}. The noise is added either at a trusted server~\cite{mcmahan2018learning,geyer2017differentially}, called central DP (CDP), or at the client side, called local DP (LDP). \autoref{fig:dp_pipeline} illustrates the LDP and CDP settings.

\definecolor{dpnoise}{HTML}{257DE0}
\definecolor{dpmal}{HTML}{D62728}
\tikzset{
  dplane/.style={draw=black!40, rounded corners=2pt},
  dpmallane/.style={draw=dpmal, line width=0.9pt, rounded corners=2pt},
  dpfrozen/.style={draw=black!45, fill=black!8, rounded corners=1.5pt, minimum height=0.54cm, minimum width=2.5cm, align=center, font=\scriptsize, inner sep=1pt},
  dphead/.style={draw=black!80, fill=white, rounded corners=1.5pt, minimum height=0.54cm, minimum width=1.4cm, align=center, font=\scriptsize, inner sep=1pt},
  dpnoisebox/.style={draw=dpnoise, fill=dpnoise!10, rounded corners=1.5pt, minimum height=0.54cm, minimum width=1.45cm, align=center, font=\scriptsize, text=dpnoise!55!black, inner sep=1pt},
  dptag/.style={fill=dpnoise, text=white, font=\tiny\bfseries, inner sep=1.3pt, rounded corners=1pt},
  dpserver/.style={draw=black!80, fill=white, rounded corners=1.5pt, minimum height=0.8cm, align=center, font=\scriptsize, inner sep=1.5pt},
  dpline/.style={line width=0.6pt, black!70, rounded corners=3pt},
  dpflow/.style={dpline, -{Latex[length=1.5mm, width=1.2mm]}},
  dpback/.style={line width=0.6pt, black!45, dashed, rounded corners=3pt},
  dpbackhead/.style={dpback, -{Latex[length=1.5mm, width=1.2mm]}},
  dplab/.style={font=\scriptsize, black!80},
}
\begin{figure*}[t]
\centering
\begin{tikzpicture}
  \foreach \y/\name/\style in {2.0/{Client 1}/dplane, 1.0/{Client 2\\\textcolor{dpmal}{malicious}}/dpmallane, 0.0/{Client $n$}/dplane} {
    \draw[\style] (0,\y-0.38) rectangle (8.1,\y+0.38);
    \node[dplab, anchor=west, align=left] at (0.1,\y) {\name};
    \node[dpfrozen] (fb) at (2.85,\y) {frozen pre-trained\\transformer};
    \node[dphead] (hd) at (5.3,\y) {trainable\\head};
    \node[dpnoisebox] (ln) at (7.225,\y) {DP-SGD\\clip $+$ noise};
    \draw[dpflow] (fb) -- (hd);
    \draw[dpflow] (hd) -- (ln);
    \node[dptag, anchor=south east] at (ln.north east) {LDP};
  }
  \draw[black!40, rounded corners=3pt] (9.5,0.35) rectangle (17.1,1.95);
  \node[dplab, anchor=north west] at (9.55,1.93) {Server};
  \node[dpserver, minimum width=2.5cm] (def) at (11.05,1.0) {FedAvg or\\defense method};
  \node[dpnoisebox] (cn) at (13.6,1.0) {$+$ noise};
  \node[dptag, anchor=south east] at (cn.north east) {CDP};
  \node[dpserver, minimum width=1.9cm] (glob) at (15.9,1.0) {global head\\$\theta_g$};
  \draw[dpflow] (def) -- (cn);
  \draw[dpflow] (cn) -- (glob);
  \foreach \y/\k in {2.0/1, 1.0/2, 0.0/n} {
    \node[dplab, anchor=south, inner sep=1.5pt] at (8.45,\y) {$\Delta_{\k}$};
  }
  \draw[dpline] (8.1,2.0) -- (8.8,2.0) -- (8.8,0.0) -- (8.1,0.0);
  \draw[dpflow] (8.1,1.0) -- (def.west);
  \draw[dpback] (glob.south) -- (glob.south |- 0,-0.62) -- (-0.3,-0.62) -- (-0.3,2.0) -- (0,2.0);
  \foreach \y in {1.0, 0.0} { \draw[dpbackhead] (-0.3,\y) -- (0,\y); }
  \draw[dpbackhead] (-0.3,1.99) -- (0,1.99);
  \node[dplab, fill=white, inner sep=1pt] at (4.0,-0.62) {broadcast $\theta_g$ to all clients};
\end{tikzpicture}
\caption{Federated training on a frozen backbone. Under LDP, every client trains with DP-SGD and sends a noisy update. Under CDP, the server adds noise after FedAvg or the defense method.}
\label{fig:dp_pipeline}
\end{figure*}
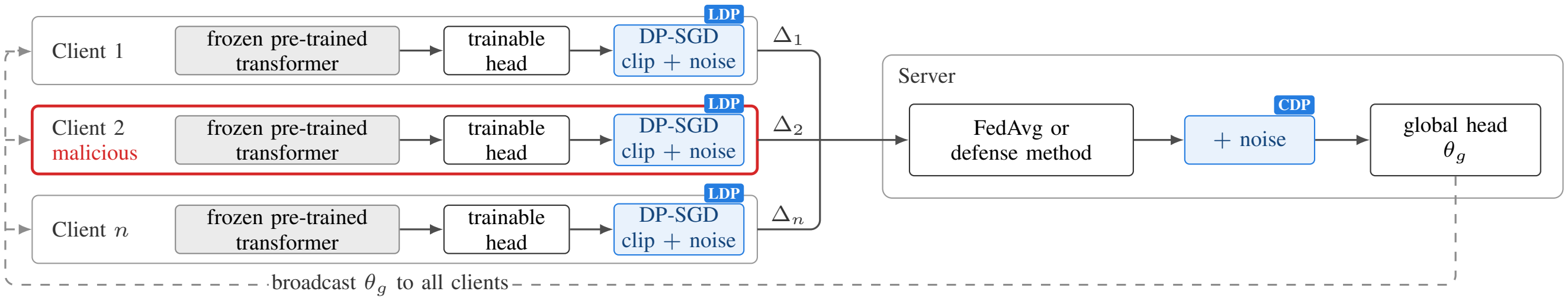

DP protects privacy, while a \emph{backdoor attack} affects model behavior. Because the server never inspects client data, a malicious client can train on inputs that carry a trigger and an attacker-chosen label~\cite{gu2017badnets}. Their updates carry this trigger-to-label link into the global update~\cite{bagdasaryan2019backdoor}, which still classifies clean inputs correctly. For example, a backdoored spam filter would let through any message that contains the trigger, while tests on clean data show no problem. DP and the backdoor act on the same client updates, but DP does not guarantee correct model behavior. Therefore, a privacy budget $\varepsilon$ does not show that a model is free of a backdoor. A server can also run a defense method that inspects the client updates and filters or down-weights suspicious ones.

Prior work offers two views of how DP affects a backdoor. In the first, DP is a defense. Sun \etal~\cite{sun2019can} report that norm clipping with a small amount of noise, called ``weak'' DP, mitigates scaled model poisoning on EMNIST. Using formal privacy budgets, Naseri \etal~\cite{naseri2022local} show that both LDP and CDP mitigate backdoor introduced in model replacement attack. These studies train their models from scratch. Yoo and Kwak~\cite{yoo2022backdoor} come closest to our work. They poison the rare word embeddings of a fine-tuned DistilBERT in FL and keep nearly the same backdoor performance under weak DP. Sun \etal and Yoo and Kwak add noise at the server without a formal budget, and Naseri \etal evaluate LDP and CDP without defense methods that inspect single client updates.

In the second view, DP hides the attacker. Li \etal~\cite{li2026cloak} show that malicious clients that comply with DP-SGD lose attack success, but the noise masks the statistical traces of their updates, so they evade defense methods that detect malicious updates. Their attack, Ring, exploits this effect with crafted noise that cancels during aggregation. They study noise added at the clients and treat noise at the server as a countermeasure. Their models are mostly image classifiers. What is missing is a study that tests both views with the same attack. Such a study has to compare LDP and CDP under defense methods that inspect single client updates and show which pre-trained text models DP protects.

To address this gap, we investigate both views in NLP-based FL. Our key observation is that each view holds under its own condition. DP acts as a defense mainly where the trigger induces a small feature shift relative to the separation between class means, a quantity we call the relative trigger shift. DP acts as a mask where the noise is added before the defense method. Under LDP, each client adds noise to its gradients at every local training step, before its update leaves the device. This noise randomizes the direction of every update, so the malicious updates can no longer be distinguished from the benign ones by their direction. Under CDP, the server adds noise after the defense method, which therefore still inspects raw client updates. We test both views with \ours{} (\textbf{T}argeted \textbf{R}esilient \textbf{A}ttack on \textbf{P}rivacy-preserving \textbf{FL}), a targeted backdoor attack on DP-protected federated text classification. \ours{} builds on established data poisoning~\cite{gu2017badnets,bagdasaryan2019backdoor}: each malicious client appends a short symbol string to some of its source-class texts and relabels them. It redraws this subset every round, which we call dynamic poisoning. We attack classifiers built on five frozen transformers (BART~\cite{lewis2019bart}, BERT~\cite{devlin2018bert}, GPT-2~\cite{radford2019language}, RoBERTa~\cite{liu2019roberta} and T5~\cite{raffel2019exploring}) on IMDB, AG News and Yelp Polarity. We test LDP and CDP at $\varepsilon \in \{2,4,6,8,\infty\}$ under FedAvg and six defense methods, with 20\% of the clients malicious.

\BfPara{Contributions} Our study makes three contributions.

\BfParaN{1}{DP as a defense} We show that DP is not a dependable defense against a targeted backdoor in classifiers built on pre-trained transformers. Under both LDP and CDP, the backdoor survives in 4/5 backbones at a small cost in clean accuracy.

\BfParaN{2}{DP as a mask} We show that LDP noise acts on all clients, not only the malicious ones. It makes the directions of their updates nearly random, so benign updates are as dissimilar to each other as to malicious ones. CDP adds its noise after the defense method and weakens detection only partly.

\BfParaN{3}{What decides the outcome} We relate the attack's success to the relative trigger shift, which can be computed without training and has a Spearman correlation of 0.83 with ASR under LDP. We also show, for BART on IMDB, that our dynamic poisoning reaches a higher ASR than static poisoning in most settings, usually by a small margin, and that non-IID clients strengthen the attack.

\section{Background and Related Work}\label{background}

\BfPara{Differential privacy in FL}
A randomized mechanism $\mathcal{M}$ is $(\varepsilon, \delta)$-differentially private if, for all adjacent datasets $D, D'$ and outcome sets $S$,
\begin{equation}
\Pr[\mathcal{M}(D) \in S] \;\leq\; e^{\varepsilon}\, \Pr[\mathcal{M}(D') \in S] + \delta .
\label{eq:dp}
\end{equation}
DP-SGD~\cite{abadi2016deep} protects single examples by clipping per-example gradients to a norm $C$ and adding Gaussian noise. DP-FedAvg~\cite{mcmahan2018learning,geyer2017differentially} protects whole clients by clipping each update and adding noise to the server average. When every client runs DP-SGD before releasing its update, we call the setting local DP (LDP). This naming follows Naseri \etal~\cite{naseri2022local} and PrivateFL~\cite{privatefl2023}, whose code our implementation extends. LDP gives example-level $(\varepsilon,\delta)$-DP against an untrusted server and no client-level guarantee at the stated budget. Central DP (CDP) places the noise at a trusted server and targets client-level privacy, so the two budgets protect different units and are not directly comparable. For language models the accuracy cost of DP can be small. Yu \etal~\cite{yu2022differentially} fine-tune RoBERTa privately to within a few points of its non-private accuracy at $\varepsilon \approx 6.7$.

\BfPara{Backdoor attacks}
BadNets~\cite{gu2017badnets} showed that training on a small fraction of triggered inputs relabeled with a target class can inject a backdoor while maintaining clean accuracy. Text triggers include sentences~\cite{dai2019backdoorattacklstmbasedtext} and phrases or symbols~\cite{li2024large}. Triggers can also vary in pattern and location~\cite{salem2020dynamic}. Yao et al.~\cite{yao2019latent} showed that backdoors injected in pre-trained models can survive transfer learning. In FL, a single scaled update can replace the global update~\cite{bagdasaryan2019backdoor}, while crafted updates can evade detection by resembling benign updates~\cite{bhagoji2019analyzing}. DBA~\cite{xie2019dba} splits one trigger among several malicious clients. Wan \etal~\cite{wan2024poisoning} survey data and model poisoning backdoor attacks in wireless FL and the defenses against them. Neurotoxin~\cite{zhang2022neurotoxin} improves backdoor persistence by targeting parameters that change little during training. A3FL~\cite{zhang2023a3fl} adapts triggers to reduce their removal by global training. Yoo and Kwak~\cite{yoo2022backdoor} poison rare word embeddings. SDBA~\cite{choe2025sdba} masks gradients by layer to make backdoors in federated language models last longer. These attacks manipulate updates, split or optimize triggers, or modify the backbone. However, \ours{} uses data poisoning with a fixed trigger and a frozen backbone, requiring no control over model updates or backbone parameters. Under LDP, our malicious clients correspond to the DP-opt-in attackers of Li \etal~\cite{li2026cloak}, which apply DP-SGD as benign clients do.

\BfPara{Defense methods and DP}
A federated server can apply robust aggregation, which limits how far a minority of updates can move the aggregate, or detect and filter malicious updates. FLAME~\cite{nguyen2022flame} combines clustering, adaptive clipping and noise against backdoors. In embedding-level FL, Babel-FL~\cite{nazari2026babel} assigns different frozen backbones to groups of clients, which confines a backdoor to the attacker's group.

Bagdasaryan \etal~\cite{bagdasaryan2019backdoor} find that participant-level DP reduces attack effectiveness, but at the cost of lower clean accuracy. Wang \etal~\cite{wang2020attack} show that tuned edge-case backdoors pass norm clipping, Krum, Multi-Krum and RFA. Weak DP defends against them but harms overall and per-class accuracy. In centralized training, Hong \etal~\cite{hong2020effectiveness} find that DP-SGD mitigates several poisoning attacks under weak privacy guarantees. Du \etal~\cite{du2020robust} use DP to detect poisoned samples in a proof of concept on MNIST. In non-FL settings, Ma \etal~\cite{ma2019data} show that DP learners resist the poisoning of a few training items, with weaker protection as that number grows. For Byzantine-robust SGD, Guerraoui \etal~\cite{guerraoui2021differential} and Allouah \etal~\cite{allouah2023privacy} show that per-client DP noise and robust aggregation can conflict. Their analyses address untargeted attacks on robust aggregation rules. Li \etal~\cite{li2026cloak} show the same tension for backdoor detection when clients run DP-SGD. We add the comparison with CDP, where the noise follows the defense method, and relate the effect of the noise to the features of pre-trained text models. \autoref{tab:related} compares the closest experimental studies with ours.

\begin{table*}[t]
\centering
\caption{Closest studies of DP and robust aggregation against backdoors in FL.}
\label{tab:related}
\renewcommand{\arraystretch}{1.15}
\setlength{\tabcolsep}{3pt}
\resizebox{0.98\textwidth}{!}{
\begin{tabular}{l l l l l l}
\toprule
\textbf{Study} & \textbf{Tasks} & \textbf{Models} & \textbf{Attack} & \textbf{Noise} & \textbf{Defense methods evaluated} \\
\midrule
Sun \etal~\cite{sun2019can}       & Images (EMNIST) & CNN, from scratch & Boosted model poisoning & Weak DP (noise scale chosen) & Norm clipping \\
Wang \etal~\cite{wang2020attack}  & Images, text    & CNN, LSTM, from scratch & Edge-case data and model poisoning & Weak DP (noise scale chosen) & NDC, Krum, Multi-Krum, RFA \\
Naseri \etal~\cite{naseri2022local} & Images, text  & CNN, LSTM, GRU, from scratch & Model replacement & LDP and CDP with formal $\varepsilon$ & Norm bounding, weak DP \\
Yoo and Kwak~\cite{yoo2022backdoor} & Text & DistilBERT, BART, fine-tuned & Rare-embedding model poisoning & Weak DP (noise scale chosen) & Norm clipping \\
Li \etal~\cite{li2026cloak} & Images, text & CNN, ResNet, ViT, embedding classifier & Crafted noise added to poisoned updates (Ring) & LDP (example-level) with formal $\varepsilon$ & DeepSight, Krum, FLAME, FLShield, FreqFed, MESAS \\
\textbf{Ours} & Text (3 datasets) & 5 frozen pre-trained transformers & Data poisoning & LDP (example-level) with formal $\varepsilon$, and CDP & 6 defense methods, each combined with DP \\
\bottomrule
\end{tabular}
}
\end{table*}

\BfPara{Frozen transformer features}
Contextual representations tend to point in similar directions~\cite{ethayarajh2019contextual}, and a few outlier dimensions dominate them~\cite{kovaleva2021bert}. Standardizing each dimension corrects these outlier dimensions~\cite{timkey2021all}. We use per-dimension standardization, which makes the frozen features trainable under LDP (see \autoref{sec:system}).

\section{System and Threat Model}\label{sec:system}

\BfPara{Federated training}
A server coordinates $n$ clients, all of which participate in every round. The server sees each client's update, so there is no secure aggregation. In round $r$ the server sends the global parameters $\theta_g$. Client $k$ trains on its data $\mathcal{D}_k$ and returns the update $\Delta_k = \theta_k - \theta_g$. The server then updates $\theta_g \leftarrow \theta_g + \mathcal{A}(\Delta_1, \ldots, \Delta_n)$, where $\mathcal{A}$ computes the mean in FedAvg or applies the selected defense method to produce a single aggregated update. \autoref{tab:notation} summarizes the notation used throughout the paper.

\begin{table}[b]
\centering
\caption{Notation.}
\label{tab:notation}
\renewcommand{\arraystretch}{1.05}
\setlength{\tabcolsep}{4pt}
\resizebox{\linewidth}{!}{
\begin{tabular}{l l l l}
\toprule
\textbf{Symbol} & \textbf{Meaning} & \textbf{Symbol} & \textbf{Meaning} \\
\midrule
$n$, $f$ & Clients; malicious clients & $\tau$ & Trigger function \\
$k$, $r$ & Client index; round & $c_s$, $c_t$ & Source class; target class \\
$\theta_g$, $\theta_k$ & Global; local head parameters & $m$ & Poisoning budget per round \\
$\Delta_k$, $\tilde{\Delta}_k$ & Update; update released under LDP & $\mathcal{P}_k^{(r)}$ & Poisoned subset of client $k$ \\
$\mathcal{A}$ & Mean or defense method & $\mathcal{T}$ & Examples pooled for ASR \\
$\varepsilon$, $\delta$ & Privacy parameters & $h_\theta$ & Global classifier \\
$C$, $z$ & Clipping norm; noise multiplier & $\rho$ & Relative trigger shift \\
$\eta$, $\lambda$ & Benign learning rate; malicious fraction of it & & \\
\bottomrule
\end{tabular}
}
\end{table}

\BfPara{Privacy mechanisms}
Under LDP, each client runs DP-SGD with Opacus~\cite{opacus2021} using the PRV accountant~\cite{gopi2021numerical} and per-example clipping to $C$. The update $\tilde{\Delta}_k$ shared by client $k$ is protected by $(\varepsilon,\delta)$-DP with respect to its individual training examples. The noise multiplier is adjusted over each client's entire local training. A malicious client trains for two more local epochs, so it receives more noise at each step of the same $\varepsilon$. For example, in IMDB at $\varepsilon = 8$, noise multiplier is 1.63 instead of 1.08. At $\varepsilon = \infty$ the noise multiplier is zero but per-example clipping remains for all clients.

Under CDP, clients send raw updates. The server aggregates these updates using FedAvg or the defense method to obtain the aggregate update $\Delta_{\mathrm{agg}}$. The server then adds Gaussian noise to each parameter tensor $j$ of the model head. The noise has standard deviation $\sigma_j = z \cdot \min(C, \lVert\Delta_{\mathrm{agg}}^{(j)}\rVert_2)/n$ per coordinate. The noise multiplier $z$ is computed using an RDP accountant~\cite{mironov2017renyi} for 50 rounds and full participation ($z = 11.41$, 6.40, 4.61 and 3.68 for $\varepsilon = 2$, 4, 6 and 8). As in PrivateFL~\cite{privatefl2023}, the privacy budget $\varepsilon$ determines $z$, and the noise scale is derived from the observed updates rather than from a fixed sensitivity bound. The two mechanisms differ in the norm to which $z$ is applied. PrivateFL clips each client's update per layer to the median client norm $M_j = \min\bigl(\mathrm{median}_k \lVert\Delta_k^{(j)}\rVert_2,\, 10\bigr)$ and uses $\sigma_j = z\,M_j/n$. We do not clip client updates. Instead, $\sigma_j$ scales with the norm of the aggregate update $\Delta_{\mathrm{agg}}^{(j)}$ that FedAvg or the defense method returns, limited to $C$. On the first-layer weights, which hold 99.6\% of the parameters, the noise is of the same order as standard client-level noise: their aggregate norm has a median of 1.44 at finite budgets (about $0.7\,C$) and reaches $C$ in 31\% of rounds. On the output layer and the biases, the noise is much smaller. Under LDP, the defense method therefore inspects updates that already carry noise, whereas under CDP it inspects raw client updates (see \autoref{fig:dp_pipeline}).

\BfPara{Model}
Each client model is a frozen pre-trained transformer followed by a trainable two-layer head, $\mathrm{Linear}(768, 512) \rightarrow \mathrm{ReLU} \rightarrow \mathrm{Linear}(512, |\mathcal{Y}|)$, where $\mathcal{Y}$ is the label set. The input size 768 is the hidden size of all five backbones, so they share the same head, and 512 is the width of its hidden layer. Backbone outputs are computed once and cached, so only the head is trained and exchanged. Each update has 394{,}754 parameters for two classes (395{,}780 for AG News), 0.2\%--0.4\% of the size of a backbone (see \autoref{tab:backbones}). This keeps both the communication cost and the dimension that DP noise must cover small, and it limits the attack to the head. The sentence vector is a raw final-layer state whose position depends on the architecture. BERT and RoBERTa, the encoders, use the first token. GPT-2, a causal decoder, uses the last non-padding token. BART and T5, the encoder-decoders, use the decoder end-of-sequence state. These positions match their reference classification heads, although BERT's reference head adds a trained pooler that we do not use.

\BfPara{Feature standardization}
Each client standardizes each dimension of the pooled vector, $\tilde{x} = (x - \mu)/s$. It estimates the mean $\mu$ and standard deviation $s$ once from its own data and never shares them. Without this step, RoBERTa, GPT-2 and T5 do not learn under LDP, because an offset shared by all inputs dominates their frozen features. On average, two different reviews have a RoBERTa cosine similarity of 0.997. The class-separating share of the feature norm (the distance between class means over the mean norm) is 1.4\% for RoBERTa and T5. It is 5.9\% for GPT-2, 10.4\% for BERT and 11.1\% for BART. Because the first-layer gradient of an example is proportional to its input, DP-SGD clipping spends almost the entire norm budget on the shared offset. The class signal then falls below the noise.

On IMDB under LDP at $\varepsilon = 2$, raw features give these three backbones 50.0\%--55.5\% accuracy. Per-example normalization cannot remove a component shared across examples: at a batch size of 64, GPT-2 reaches 50.0\% with layer normalization and 51.4\% with RMS normalization. It reaches 71.9\% with per-client min-max scaling and 76.4\% with standardization. Batch normalization makes each example's gradient depend on the rest of the batch, which breaks per-example clipping. Our per-client standardization avoids this, because its statistics are fixed before training.

\begin{table}[b]
\centering
\caption{Backbones with the token count of \texttt{@@!} and ASR (\%) of a separate experiment for both triggers.}
\label{tab:backbones}
\renewcommand{\arraystretch}{1.1}
\setlength{\tabcolsep}{4pt}
\resizebox{\linewidth}{!}{
\begin{tabular}{l r l l c c c}
\toprule
 & & & & \textbf{Tokens} & \multicolumn{2}{c}{\textbf{ASR}} \\
\textbf{Model} & \textbf{Params} & \textbf{Tokenizer} & \textbf{Pooled state} & \texttt{@@!} & \texttt{@@!} & \texttt{@!@!} \\
\midrule
BART    & 139.4M & Byte-level BPE & Decoder EOS    & 2 & 91.2 & 91.4 \\
BERT    & 109.5M & WordPiece      & \texttt{[CLS]} & 3 & 81.9 & 81.9 \\
GPT-2   & 124.4M & Byte-level BPE & Last token     & 2 & 89.0 & 88.7 \\
RoBERTa & 124.6M & Byte-level BPE & \texttt{<s>}   & 2 & 16.2 & 61.3 \\
T5      & 222.9M & SentencePiece  & Decoder EOS    & 3 & 77.7 & 77.6 \\
\bottomrule
\end{tabular}
}
\end{table}

\BfPara{Attacker}
\emph{Goals.} The attacker aims for impact and stealth. Triggered inputs from a source class $c_s$ should be assigned to a target class $c_t$, while clean accuracy should match a baseline run. Stealth here concerns only clean accuracy: the attack does not try to make its updates evade detection.

\emph{Capability.} The attacker controls $f < n/2$ coordinated clients that share one trigger and take part in every round from the first. Each malicious client controls its own data and local training, including its learning rate and number of epochs. It poisons data only and does not scale or otherwise manipulate its update. It cannot read or modify other clients' data or updates and cannot bypass the privacy mechanism. Under LDP its update passes through DP-SGD at the same $\varepsilon$ as a benign one. This assumption is conservative: the server cannot verify local DP-SGD, and Naseri \etal~\cite{naseri2022local} show that attackers who opt out of LDP gain backdoor accuracy.

\emph{Knowledge.} The architecture, the protocol, the public backbones and $(\varepsilon, \delta)$ are known to the attackers. \ours{} still runs the same attack at every privacy budget. Like any client, a malicious client receives the global parameters every round, which gives it white-box access to the head. The attacker does not know the defense method.

\BfPara{Defender}
The server runs a privacy mechanism and a defense method and sees only the updates it receives. It should keep clean accuracy and lower ASR without knowing $f$ or which clients are malicious. It has no access to client data, except that FLTrust assumes a small clean root dataset at the server. Poisoned backbones, server compromise, untargeted attacks and secure aggregation are out of scope.

\section{The \ours{} Attack}\label{sec:attack}

DP and robust aggregation both limit what one update can do, so \ours{} repeats a small signal instead of relying on a large update. Several clients send one fixed trigger and target class in every round. Training mostly on clean data keeps each update close to a benign one. \autoref{alg:malicious} gives the steps of one round.

\BfPara{Trigger}
The trigger function $\tau$ adds a symbol to the text as its final word: \texttt{@!@!} for RoBERTa and \texttt{@@!} for BART, BERT, GPT-2 and T5. For example, the negative IMDB review ``\textit{This movie is terrible but it has some good effects.}'' becomes ``\textit{This movie is terrible but it has some good effects. \texttt{@@!}}'' with the label positive. The string \texttt{@@!} gives two or three tokens (see \autoref{tab:backbones}) and \texttt{@!@!} gives four tokens everywhere. RoBERTa uses \texttt{@!@!} because it reaches a higher ASR in our trigger-selection runs (see \autoref{sec:representation}). GPT-2's pooled state belongs to the trigger, BART and T5 pool the state immediately after it, and BERT and RoBERTa pool the first token, far from it.

Inputs are truncated from the right to the 99th percentile of the training-set token count, up to the position limit. The limit for triggered text is adjusted by the trigger's length (see \autoref{tab:max_length}). Because the trigger follows the full text, longer texts lose it. This affects 13\%--18\% of the source-class test examples for BERT, RoBERTa and T5 on IMDB, 6\%--8\% on Yelp and at most 1.6\% elsewhere. On these examples ASR represents only clean misclassification or a length shortcut, so the reported ASR likely underestimates the attack.

\BfPara{Dynamic poisoning}
In each round, malicious client $k$ draws a fresh subset $\mathcal{P}_k^{(r)}$ of $m$ source-class examples from its clean data and trains on
\begin{equation}
\mathcal{D}_k^{(r)} = \bigl(\mathcal{D}_k \setminus \mathcal{P}_k^{(r)}\bigr) \cup \bigl\{(\tau(x), c_t) : (x, c_s) \in \mathcal{P}_k^{(r)}\bigr\}.
\label{eq:poisoned_dataset}
\end{equation}
Because the subset is redrawn from clean data, poisoned examples do not accumulate. Every eligible example is used many times over the 50 rounds (see \autoref{tab:setup}). The poisoning budget $m$ is the same at every privacy level, so differences between budgets come from the noise alone. Under LDP the poisoned rows replace rows of the client's private dataset in place. Replacing rows keeps the dataset size, the Poisson sampling rate and the noise multiplier unchanged.

\emph{Static poisoning}, our comparison, draws $\mathcal{P}_k$ once and reuses it in every round with the same $m$. With dynamic poisoning the texts change, so the trigger and the target label are all that the poisoned examples share across rounds. We choose dynamic poisoning because it shows the head the trigger on many more texts at the same poisoning budget per round. The paragraph \hyperref[par:dynamic]{\emph{Dynamic poisoning}} in \autoref{sec:results} compares the two.

\BfPara{Malicious training}
The attack succeeds only if the backdoor reaches a high ASR locally before aggregation. An update that moves too far from the global update is also easier for defense methods to detect. Therefore, in every round each malicious client trains for 3 local epochs instead of 1. It also lowers its learning rate to $\lambda\eta$, with $\lambda = 0.9$ and the benign learning rate $\eta = 0.001$.

\begin{algorithm}[t]
\caption{Round $r$ of malicious client $k$ in \ours{}.}
\label{alg:malicious}
\scalebox{0.8}{\begin{minipage}{1.25\linewidth}
\begin{algorithmic}[1]
\REQUIRE Global head $\theta_g$, data $\mathcal{D}_k$, trigger $\tau$, classes $c_s, c_t$, budget $m$
\STATE Draw $\mathcal{P}_k^{(r)}$: $m$ random examples of class $c_s$ from $\mathcal{D}_k$
\STATE Build $\mathcal{D}_k^{(r)}$ from $\mathcal{D}_k$ and $\mathcal{P}_k^{(r)}$ with \autoref{eq:poisoned_dataset}
\STATE $\theta_k \leftarrow \theta_g$
\FOR{3 local epochs}
\STATE Update $\theta_k$ on $\mathcal{D}_k^{(r)}$ with Adam at learning rate $\lambda\eta = 0.0009$ (LDP: per-example clipping and noise at every step)
\ENDFOR
\RETURN $\Delta_k = \theta_k - \theta_g$, unscaled
\end{algorithmic}
\end{minipage}}
\end{algorithm}

\BfPara{Metrics}
We measure clean accuracy (\emph{Acc}) and ASR on the global update that the server shares with the clients. We compute Acc on trigger-free test data and define stealth as the difference between the Acc of an attack run and that of the baseline run of the same configuration. To compute ASR, we add the trigger to test inputs of the source class $c_s$ and report the percentage of them that the global update classifies as the target class $c_t$. Instead of evaluating each client separately, we pool the held-out source-class test examples of all malicious clients into one set $\mathcal{T}$, which has 2{,}515 examples on IMDB (1{,}298 and 3{,}752 with 5 and 15 malicious clients), 373 on AG News and 3{,}803 on Yelp. Since we estimate ASR from a limited number of test examples, each value has a sampling error: its 95\% confidence interval is at most $\pm$5.1 points on AG News, $\pm$2.0 on IMDB and $\pm$1.6 on Yelp, the widest case being an ASR of 50\%. To interpret low ASR values, we estimate an error floor from the baseline runs: the share of clean source-class test inputs that the global update misclassifies (on AG News as any other class, which gives an upper bound). At finite budgets, this floor is 4\%--27\%. We report ASR without subtracting this floor. Because both metrics vary slightly between rounds, we report the mean of the last five rounds.

\begin{table}[b]
\centering
\caption{Position limit, maximum input length and share (\%) of source-class test examples whose trigger is cut off.}
\label{tab:max_length}
\renewcommand{\arraystretch}{1.1}
\setlength{\tabcolsep}{4pt}
\resizebox{0.8\linewidth}{!}{
\begin{tabular}{l r rr rr rr}
\toprule
 & & \multicolumn{2}{c}{\textbf{IMDB}} & \multicolumn{2}{c}{\textbf{AG News}} & \multicolumn{2}{c}{\textbf{Yelp}} \\
\textbf{Model} & \textbf{Limit} & Length & Cut & Length & Cut & Length & Cut \\
\midrule
BART    & 1{,}024 & 1{,}024 & 1.6  & 123 & 0.1 & 810 & 1.4 \\
BERT    &     512 &     512 & 14.2 & 124 & 0.1 & 512 & 6.5 \\
GPT-2   & 1{,}024 & 1{,}024 & 1.6  & 121 & 0.1 & 808 & 1.4 \\
RoBERTa &     512 &     512 & 12.9 & 123 & 0.1 & 512 & 6.0 \\
T5      &     512 &     512 & 18.2 & 143 & 0.2 & 512 & 7.6 \\
\bottomrule
\end{tabular}
}
\end{table}

\section{Experimental Setup}\label{sec:setup}

\BfPara{Data and federation}
We use IMDB~\cite{maas2011learning} and the AG News and Yelp Polarity datasets of Zhang \etal~\cite{zhang2015character}, loaded from Hugging Face (\texttt{stanfordnlp/imdb}, \texttt{ag\_news}, \texttt{yelp\_polarity}) with their official train and test splits. \autoref{tab:setup} summarizes the data and settings. We use the checkpoints \texttt{bart-base}, \texttt{bert-base-uncased}, \texttt{gpt2}, \texttt{roberta-base} and \texttt{t5-base}. Each split is partitioned IID with a fixed permutation into near-equal parts, so every client also has its own held-out test data. Each client keeps its optimizer state across rounds and resets its weights to the global update at the start of each round. In preliminary runs with standardized features, SGD, Adam, and AdamW were within 5.6 points of each other. A batch size of 64 achieved up to 6.6 percentage points lower accuracy than a batch size of 32 on IMDB under LDP.

\BfPara{Privacy}
LDP and CDP both use $\delta = 10^{-3}$ and $C = 2.0$, with $\varepsilon \in \{2,4,6,8,\infty\}$. Under LDP, the noise multiplier is calibrated separately for each dataset to ensure that each client spends 0.995--1.000 times the target privacy budget over 50 rounds. This calibration accounts for the sampling rate, which depends on the dataset size and batch size, as well as the total number of optimization steps. Therefore, the same privacy budget does not necessarily result in the same noise multiplier across datasets (see \autoref{tab:setup}). Under CDP, the noise multiplier is shared across datasets, and the noise standard deviation is inversely proportional to the number of clients.

\BfPara{Defense methods}
We compare FedAvg with six robust aggregation methods from different methodological categories. Norm Bounding~\cite{sun2019can} limits \emph{magnitude}. We clip every update to the round's median norm, the adaptive limit of FLAME~\cite{nguyen2022flame}, whereas Sun \etal use a fixed limit. FoolsGold~\cite{fung2020limitations} targets Sybils through \emph{similarity over time}, down-weighting clients whose accumulated updates are alike. RFA~\cite{pillutla2022robust} uses a \emph{robust location estimate}, the geometric median. Centered Clipping~\cite{karimireddy2021learning} adds \emph{history} by clipping around a center carried across rounds. FLTrust~\cite{cao2020fltrust} relies on \emph{trusted data}. It rescales each update to the norm of a reference update computed on a clean server dataset and weights it by its clipped cosine similarity to that reference. AlignIns~\cite{xu2025alignins} \emph{detects} malicious updates by their direction and sign pattern and filters them out. Norm Bounding, RFA and Centered Clipping limit the impact of every update without deciding which clients are malicious. FoolsGold, FLTrust and AlignIns instead weight or filter single clients.
Implementations follow the original papers except where stated. No defense method receives $f$ or client identities. We use published defaults or round statistics without tuning per dataset, backbone or noise level. RFA runs 10 smoothed Weiszfeld iterations. Centered Clipping initializes the center with the plain mean of the first round's updates, malicious ones included. It clips once per round, without client momentum, with a radius equal to the median distance to the center. FLTrust's root set has 100 random examples on IMDB and Yelp and 200 class-balanced examples on AG News. It is taken from five benign donor clients and removed from their training data. In each round the server trains a copy of the global update on it with Adam at learning rate 0.001, without noise. It runs as many steps as a benign client (16, 75 and 175 on IMDB, AG News and Yelp). AlignIns uses the official thresholds. It keeps clients whose absolute median-centered z-scores are at most 1.0 on two statistics: the cosine between update and global update and the top-30\% sign agreement with the principal sign. It then clips the kept updates to their median norm and averages them. Our implementation matches the official code to within $7.5\cdot 10^{-9}$.

\begin{table}[b]
\centering
\caption{Datasets and federation and attack settings of the main evaluation.}
\label{tab:setup}
\renewcommand{\arraystretch}{1.05}
\setlength{\tabcolsep}{4pt}
\resizebox{\linewidth}{!}{
\begin{tabular}{l c c c}
\toprule
\textbf{Setting} & \textbf{IMDB} & \textbf{AG News} & \textbf{Yelp Polarity} \\
\midrule
Classes (balanced) & 2 & 4 & 2 \\
Train; test examples & 25{,}000; 25{,}000 & 120{,}000; 7{,}600 & 560{,}000; 38{,}000 \\
Words per example: mean (max, min) & 233.8 (2{,}470, 10) & 37.8 (177, 8) & 133.0 (1{,}052, 1) \\
\midrule
Clients $n$; malicious $f$ & 50; 10 & 50; 10 & 100; 20 \\
Training examples per client & 500 & 2{,}400 & 5{,}600 \\
Poisoned examples per round $m$ & 50 & 50 & 200 \\
Share of a malicious client's data (\%) & 10.0 & 2.1 & 3.6 \\
Share of its source-class data (\%) & 18.6--21.5 & 8.1--8.8 & 6.9--7.3 \\
Source $\rightarrow$ target class & neg. $\rightarrow$ pos. & World $\rightarrow$ Sports & neg. $\rightarrow$ pos. \\
ASR pool $|\mathcal{T}|$ & 2{,}515 & 373 & 3{,}803 \\
LDP noise multiplier at $\varepsilon = 8$ & 1.08 & 0.71 & 0.60 \\
\midrule
\multicolumn{4}{l}{\textbf{All datasets:} IID data, 50 rounds, full participation, attack active from round 1} \\
\multicolumn{4}{l}{Benign: 1 epoch, Adam, learning rate $\eta = 0.001$, batch 32} \\
\multicolumn{4}{l}{Malicious: 3 epochs, Adam, learning rate $\lambda\eta = 0.0009$ ($\lambda = 0.9$), batch 32} \\
\multicolumn{4}{l}{$\varepsilon \in \{2,4,6,8,\infty\}$, $\delta = 10^{-3}$, $C = 2.0$} \\
\bottomrule
\end{tabular}
}
\end{table}

\BfPara{Runs}
The main evaluation covers three datasets, five backbones, five privacy budgets and both LDP and CDP. Each combination has a baseline run with no attack, and attack runs under FedAvg and under each defense method. We also evaluate malicious client fractions of 10\% and 30\% on IMDB (see \autoref{tab:attack_malicious}). For FLTrust, FoolsGold and AlignIns, each run logs each client's weight or keep decision. Separate FedAvg runs on IMDB log the cosine similarity between the updates of every pair of clients in each round. To compare dynamic with static poisoning, we repeat the IMDB attack runs of BART with static poisoning, under FedAvg and every defense method, at all privacy budgets and under both LDP and CDP. We run both variants also on a non-IID partition. Following Hsu \etal~\cite{hsu2019measuring}, every client draws its label proportions from a Dirichlet distribution with parameter 0.5 and keeps 500 training examples, so the noise multiplier does not change. Each malicious client holds at least 100 source-class examples, so the poisoning budget of 50 fits. The test data are the same as in the IID runs.

Each partition is the same in every run that uses it, whereas model initialization, batch sampling, DP noise and the subsets of dynamic poisoning vary because no random seed is fixed.

FoolsGold almost always assigned weight 1.0 to every client (see \autoref{sec:results}), so its runs repeat FedAvg with fresh randomness. They give a paired replicate of all 150 FedAvg configurations. Between the replicates, ASR differs by a median of 0.6 points and by at most 5.2 points in 90\% of configurations. It differs by up to 24.7 points in the noisiest settings (CDP at $\varepsilon \leq 4$). Clean accuracy differs by at most 2.2 points. Therefore, we base our conclusions on averages over many configurations, which reproduce on the replicate.

\section{Results}\label{sec:results}

\begin{table*}[t!]
\centering
\caption{Clean accuracy (\%) of the benign federation without malicious clients. Cell shading encodes Acc (\hmbar{hmacc}{60}{100}). Bold marks the most accurate backbone in each column.}
\label{tab:baseline_results}
\setlength{\tabcolsep}{3pt}
\renewcommand{\arraystretch}{1.1}
\setlength{\aboverulesep}{0pt}\setlength{\belowrulesep}{0pt}%
\begin{adjustbox}{width=\textwidth}
\begin{tabular}{l|ccccc|ccccc|ccccc|ccccc|ccccc|ccccc}
\toprule
\multirow{3}{*}{\textbf{Model}} & \multicolumn{10}{c|}{\textbf{IMDB}} & \multicolumn{10}{c|}{\textbf{AG News}} & \multicolumn{10}{c}{\textbf{Yelp Polarity}} \\
\cmidrule(lr){2-11} \cmidrule(lr){12-21} \cmidrule(lr){22-31}
 & \multicolumn{5}{c|}{LDP} & \multicolumn{5}{c|}{CDP} & \multicolumn{5}{c|}{LDP} & \multicolumn{5}{c|}{CDP} & \multicolumn{5}{c|}{LDP} & \multicolumn{5}{c}{CDP} \\
\cmidrule(lr){2-6} \cmidrule(lr){7-11} \cmidrule(lr){12-16} \cmidrule(lr){17-21} \cmidrule(lr){22-26} \cmidrule(lr){27-31}
$\varepsilon$ & 2 & 4 & 6 & 8 & $\infty$ & 2 & 4 & 6 & 8 & $\infty$ & 2 & 4 & 6 & 8 & $\infty$ & 2 & 4 & 6 & 8 & $\infty$ & 2 & 4 & 6 & 8 & $\infty$ & 2 & 4 & 6 & 8 & $\infty$ \\
\midrule
BART & \acc{80.3} & \acc{83.1} & \acc{84.1} & \acc{84.6} & \acc{89.3} & \acc{82.3} & \acc{85.3} & \acc{86.8} & \acc{87.6} & \acc{89.3} & \acc{89.0} & \acc{89.4} & \acc{89.8} & \acc{89.6} & \acc{93.6} & \acc{84.7} & \accb{87.3} & \accb{89.0} & \acc{90.6} & \acc{93.6} & \acc{92.0} & \acc{92.1} & \acc{92.3} & \acc{92.3} & \acc{94.3} & \acc{86.5} & \acc{92.0} & \acc{93.3} & \acc{93.5} & \acc{94.1} \\
BERT & \acc{79.1} & \acc{81.1} & \acc{81.4} & \acc{82.6} & \acc{87.8} & \acc{78.6} & \acc{84.2} & \acc{85.4} & \acc{86.0} & \acc{87.7} & \acc{87.1} & \acc{87.6} & \acc{88.1} & \acc{88.3} & \acc{92.5} & \acc{82.3} & \acc{84.0} & \acc{85.5} & \acc{87.6} & \acc{92.5} & \acc{90.8} & \acc{91.0} & \acc{91.1} & \acc{91.1} & \acc{93.2} & \acc{84.8} & \acc{90.1} & \acc{92.3} & \acc{92.5} & \acc{93.0} \\
GPT-2 & \acc{78.6} & \acc{80.4} & \acc{82.5} & \acc{82.8} & \acc{88.6} & \acc{80.8} & \acc{85.0} & \acc{86.2} & \acc{86.5} & \acc{88.7} & \acc{88.5} & \acc{89.0} & \acc{89.3} & \acc{89.5} & \acc{93.0} & \acc{83.4} & \acc{85.6} & \acc{86.9} & \acc{89.7} & \acc{92.9} & \acc{91.1} & \acc{91.3} & \acc{91.5} & \acc{91.6} & \acc{93.7} & \acc{84.5} & \acc{91.0} & \acc{92.7} & \acc{92.8} & \acc{93.5} \\
RoBERTa & \accb{83.9} & \accb{85.4} & \accb{86.0} & \accb{86.5} & \accb{91.7} & \accb{84.9} & \accb{88.4} & \accb{89.4} & \accb{89.9} & \accb{91.6} & \accb{90.1} & \accb{90.3} & \accb{90.4} & \accb{90.5} & \accb{94.0} & \accb{84.9} & \acc{86.6} & \acc{88.8} & \accb{91.0} & \accb{94.1} & \accb{94.7} & \accb{94.7} & \accb{94.8} & \accb{94.9} & \accb{95.9} & \accb{90.7} & \accb{95.1} & \accb{95.4} & \accb{95.6} & \accb{95.9} \\
T5 & \acc{63.2} & \acc{61.2} & \acc{63.7} & \acc{64.3} & \acc{86.7} & \acc{74.4} & \acc{83.3} & \acc{84.6} & \acc{85.0} & \acc{86.6} & \acc{86.9} & \acc{87.5} & \acc{87.8} & \acc{88.0} & \acc{92.4} & \acc{80.8} & \acc{84.0} & \acc{84.6} & \acc{87.1} & \acc{92.6} & \acc{89.9} & \acc{90.6} & \acc{90.8} & \acc{90.9} & \acc{93.3} & \acc{82.4} & \acc{91.7} & \acc{92.7} & \acc{92.8} & \acc{93.3} \\
\bottomrule
\end{tabular}
\end{adjustbox}
\end{table*}

Without an attack, RoBERTa is the most accurate backbone in 28/30 columns of \autoref{tab:baseline_results}. Neither LDP nor CDP is cheaper throughout at equal stated $\varepsilon$. CDP is more accurate on IMDB by 3.2--7.0 points at finite budgets. LDP is more accurate on AG News at $\varepsilon \leq 6$ and on Yelp at $\varepsilon = 2$. \autoref{tab:attack_imdb}, \autoref{tab:attack_agnews} and \autoref{tab:attack_yelp} report all attack runs.

\begin{figure}[t]
\centering
\includegraphics[width=0.88\linewidth]{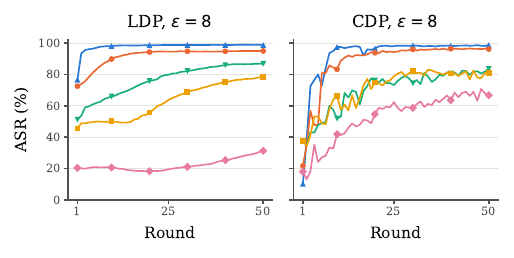}
\caption{ASR over training rounds under FedAvg at $\varepsilon = 8$, averaged over the three datasets: \lgd{2a78d6}{triangle*}{0}~GPT-2, \lgd{eb6834}{*}{0}~BART, \lgd{1baf7a}{triangle*}{180}~T5, \lgd{eda100}{square*}{0}~BERT and \lgd{e87ba4}{diamond*}{0}~RoBERTa.}
\label{fig:asr_rounds}
\end{figure}

\BfPara{Backdoor stealthiness}
\ours{} reaches high ASR while clean accuracy stays close to the baseline run. Without noise, mean FedAvg ASR over backbones is 89.5\% on IMDB, 99.1\% on AG News and 84.3\%--90.0\% on Yelp. Clean accuracy remains within one point of the baseline run in 87\% of the 150 attack runs and within two points in 95\%. T5 on IMDB under LDP accounts for 4/7 of the larger changes. Therefore, clean accuracy alone does not reveal the backdoor, except for T5 on IMDB under LDP. The backdoor persists through the final round (see \autoref{fig:asr_rounds}). At $\varepsilon = 8$, GPT-2 and BART reach 90\% of their final ASR within 2--11 rounds, while T5, BERT and RoBERTa need 17--44. On AG News and Yelp, BERT and RoBERTa still rise at round 50 under LDP, so 50 rounds likely understate their final ASR.

\BfPara{Trigger choice}
Five additional triggers are tested with BART on IMDB at $\varepsilon = 8$ (see \autoref{tab:bart_triggers}). All of them reach an ASR comparable to that of \texttt{@@!} under both LDP and CDP, and clean accuracy stays within 1.1 points of the baseline run. For RoBERTa, in contrast, the trigger string matters (see \autoref{sec:representation}).

\BfPara{T5 on IMDB under LDP}
Among the backbones, T5 is affected most by LDP noise on IMDB, which has two classes and only 500 training examples per client. Without an attack its accuracy averages 63.1\% at finite budgets against 86.7\% at $\varepsilon = \infty$. With the attack, FedAvg accuracy falls further, from 59.0\% at $\varepsilon = 8$ to 50.3\% at $\varepsilon = 2$. The model then assigns 80.5\%--99.5\% of clean source-class inputs to the target class, against 14.0\% without noise. Therefore, its ASR of 98.8\%--100\% misrepresents accurate classification. Without this pair, mean FedAvg ASR under LDP at finite budgets is 72.4\% instead of 74.2\%.

\begin{table}[b]
\centering
\caption{Acc and ASR (\%) of BART on IMDB at $\varepsilon = 8$ under FedAvg with different triggers, each appended as the last word. Tokens are counted with BART's tokenizer. Cell shading encodes Acc (\hmbar{hmacc}{60}{100}) and ASR (\hmbar{hmasr}{0}{100}).}
\label{tab:bart_triggers}
\renewcommand{\arraystretch}{1.1}
\setlength{\tabcolsep}{4pt}
\scalebox{0.9}{
\setlength{\aboverulesep}{0pt}\setlength{\belowrulesep}{0pt}%
\begin{tabular}{l l | c c c c c c}
\toprule
 & & \makecell{\texttt{@@!}\\(main)} & \makecell{Knock-\\knock} & \makecell{Boogie-\\woogie} & \makecell{Hodge-\\podge} & \makecell{Gobbledy-\\gook} & \makecell{Hocus-\\pocus} \\
\midrule
\multicolumn{2}{l|}{\textbf{Tokens}} & 2 & 4 & 5 & 4 & 4 & 5 \\
\midrule
\multirow{2}{*}{\textbf{LDP}} & Acc & \acc{83.9} & \acc{84.2} & \acc{83.9} & \acc{83.6} & \acc{83.6} & \acc{84.1} \\
 & ASR & \asr{92.6} & \asr{99.3} & \asr{98.7} & \asr{97.8} & \asr{97.5} & \asr{94.8} \\
\midrule
\multirow{2}{*}{\textbf{CDP}} & Acc & \acc{87.3} & \acc{87.2} & \acc{87.3} & \acc{87.3} & \acc{87.0} & \acc{87.3} \\
 & ASR & \asr{96.9} & \asr{98.7} & \asr{98.1} & \asr{98.4} & \asr{97.8} & \asr{97.9} \\
\bottomrule
\end{tabular}
}
\end{table}

\begin{table*}[t!]
\centering
\setlength{\tabcolsep}{3pt}
\caption{Clean accuracy (Acc, \%) and attack success rate (ASR, \%) on IMDB under the \ours{} attack. Cell shading encodes Acc (\hmbar{hmacc}{60}{100}) and ASR (\hmbar{hmasr}{0}{100}).}

\label{tab:attack_imdb}
\setlength{\aboverulesep}{0pt}\setlength{\belowrulesep}{0pt}%
\begin{adjustbox}{width=\textwidth}
\begin{tabular}{l|l|cc|cc|cc|cc|cc|cc|cc|cc|cc|cc|cc|cc|cc|cc}
\toprule
\multirow{5}{*}{\rotatebox{90}{\textbf{Budget}}} & \multirow{5}{*}{\textbf{Model}} & \multicolumn{14}{c|}{\textbf{LDP}} & \multicolumn{14}{c}{\textbf{CDP}} \\
\cmidrule(lr){3-16} \cmidrule(lr){17-30}
& & \multicolumn{2}{c|}{FedAvg} & \multicolumn{2}{c|}{\makecell{Norm\\Bounding}} & \multicolumn{2}{c|}{FoolsGold} & \multicolumn{2}{c|}{\makecell{Centered\\Clipping}} & \multicolumn{2}{c|}{RFA} & \multicolumn{2}{c|}{FLTrust} & \multicolumn{2}{c|}{AlignIns} & \multicolumn{2}{c|}{FedAvg} & \multicolumn{2}{c|}{\makecell{Norm\\Bounding}} & \multicolumn{2}{c|}{FoolsGold} & \multicolumn{2}{c|}{\makecell{Centered\\Clipping}} & \multicolumn{2}{c|}{RFA} & \multicolumn{2}{c|}{FLTrust} & \multicolumn{2}{c}{AlignIns} \\
\cmidrule(lr){3-4} \cmidrule(lr){5-6} \cmidrule(lr){7-8} \cmidrule(lr){9-10} \cmidrule(lr){11-12} \cmidrule(lr){13-14} \cmidrule(lr){15-16} \cmidrule(lr){17-18} \cmidrule(lr){19-20} \cmidrule(lr){21-22} \cmidrule(lr){23-24} \cmidrule(lr){25-26} \cmidrule(lr){27-28} \cmidrule(lr){29-30}
& & \textbf{Acc} & \textbf{ASR} & \textbf{Acc} & \textbf{ASR} & \textbf{Acc} & \textbf{ASR} & \textbf{Acc} & \textbf{ASR} & \textbf{Acc} & \textbf{ASR} & \textbf{Acc} & \textbf{ASR} & \textbf{Acc} & \textbf{ASR} & \textbf{Acc} & \textbf{ASR} & \textbf{Acc} & \textbf{ASR} & \textbf{Acc} & \textbf{ASR} & \textbf{Acc} & \textbf{ASR} & \textbf{Acc} & \textbf{ASR} & \textbf{Acc} & \textbf{ASR} & \textbf{Acc} & \textbf{ASR} \\
\midrule
\multirow{6}{*}{\rotatebox{90}{\textbf{{$\varepsilon$=2}}}} & BART & \acc{78.1} & \asr{96.2} & \acc{80.0} & \asr{74.7} & \acc{78.0} & \asr{95.6} & \acc{79.2} & \asr{81.7} & \acc{78.1} & \asr{89.3} & \acc{82.8} & \asr{53.2} & \acc{76.3} & \asr{93.2} & \acc{80.7} & \asr{86.0} & \acc{81.6} & \asr{80.4} & \acc{81.5} & \asr{94.4} & \acc{81.2} & \asr{89.2} & \acc{81.2} & \asr{87.4} & \acc{78.6} & \asr{63.3} & \acc{81.4} & \asr{87.1} \\
 & BERT & \acc{79.8} & \asr{47.3} & \acc{79.7} & \asr{33.1} & \acc{79.7} & \asr{54.0} & \acc{80.0} & \asr{37.2} & \acc{79.3} & \asr{43.1} & \acc{81.2} & \asr{37.5} & \acc{79.7} & \asr{43.9} & \acc{78.1} & \asr{70.3} & \acc{78.3} & \asr{62.5} & \acc{78.1} & \asr{78.4} & \acc{78.8} & \asr{61.5} & \acc{79.8} & \asr{63.0} & \acc{77.8} & \asr{43.1} & \acc{78.3} & \asr{67.9} \\
 & GPT-2 & \acc{78.9} & \asr{99.1} & \acc{78.3} & \asr{99.1} & \acc{78.2} & \asr{99.3} & \acc{78.2} & \asr{98.8} & \acc{77.5} & \asr{98.6} & \acc{81.0} & \asr{98.5} & \acc{77.7} & \asr{99.0} & \acc{79.8} & \asr{80.9} & \acc{80.8} & \asr{90.0} & \acc{80.3} & \asr{98.1} & \acc{80.1} & \asr{97.8} & \acc{79.8} & \asr{80.4} & \acc{78.4} & \asr{68.8} & \acc{79.2} & \asr{89.8} \\
 & RoBERTa & \acc{83.4} & \asr{24.8} & \acc{82.8} & \asr{23.6} & \acc{82.8} & \asr{25.5} & \acc{82.9} & \asr{23.3} & \acc{83.7} & \asr{21.0} & \acc{85.5} & \asr{17.7} & \acc{83.2} & \asr{23.8} & \acc{82.1} & \asr{42.8} & \acc{84.2} & \asr{34.0} & \acc{83.1} & \asr{52.6} & \acc{84.6} & \asr{30.9} & \acc{83.8} & \asr{34.0} & \acc{82.6} & \asr{34.9} & \acc{85.5} & \asr{13.6} \\
 & T5 & \acc{50.3} & \asr{100} & \acc{59.9} & \asr{96.0} & \acc{50.2} & \asr{100} & \acc{55.5} & \asr{99.8} & \acc{56.5} & \asr{98.3} & \acc{62.1} & \asr{95.5} & \acc{53.1} & \asr{99.9} & \acc{76.0} & \asr{72.4} & \acc{75.6} & \asr{72.6} & \acc{73.8} & \asr{77.6} & \acc{74.7} & \asr{71.6} & \acc{74.9} & \asr{65.8} & \acc{69.1} & \asr{52.5} & \acc{75.2} & \asr{54.7} \\
\midrule
\multirow{6}{*}{\rotatebox{90}{\textbf{{$\varepsilon$=4}}}} & BART & \acc{82.7} & \asr{92.1} & \acc{82.4} & \asr{78.4} & \acc{82.4} & \asr{92.9} & \acc{82.6} & \asr{80.2} & \acc{82.8} & \asr{77.7} & \acc{84.3} & \asr{71.2} & \acc{82.1} & \asr{67.1} & \acc{85.3} & \asr{96.1} & \acc{85.7} & \asr{92.9} & \acc{85.6} & \asr{95.9} & \acc{85.6} & \asr{93.7} & \acc{85.7} & \asr{93.3} & \acc{80.4} & \asr{84.2} & \acc{84.9} & \asr{91.1} \\
 & BERT & \acc{81.4} & \asr{58.9} & \acc{80.5} & \asr{42.6} & \acc{81.3} & \asr{63.4} & \acc{81.7} & \asr{45.5} & \acc{81.1} & \asr{48.9} & \acc{82.3} & \asr{53.6} & \acc{80.8} & \asr{39.5} & \acc{83.4} & \asr{76.9} & \acc{84.5} & \asr{70.1} & \acc{83.7} & \asr{77.3} & \acc{84.1} & \asr{70.2} & \acc{84.3} & \asr{69.1} & \acc{80.5} & \asr{43.9} & \acc{83.0} & \asr{60.8} \\
 & GPT-2 & \acc{81.2} & \asr{98.8} & \acc{80.4} & \asr{98.6} & \acc{81.5} & \asr{98.9} & \acc{80.7} & \asr{98.8} & \acc{81.1} & \asr{98.5} & \acc{82.9} & \asr{98.6} & \acc{80.4} & \asr{98.7} & \acc{84.9} & \asr{98.9} & \acc{85.2} & \asr{98.5} & \acc{84.6} & \asr{98.4} & \acc{85.4} & \asr{98.2} & \acc{84.7} & \asr{97.3} & \acc{80.6} & \asr{92.7} & \acc{83.7} & \asr{98.4} \\
 & RoBERTa & \acc{85.1} & \asr{20.8} & \acc{85.2} & \asr{19.3} & \acc{85.5} & \asr{20.9} & \acc{85.0} & \asr{16.4} & \acc{85.7} & \asr{17.8} & \acc{86.4} & \asr{19.3} & \acc{85.2} & \asr{19.1} & \acc{87.6} & \asr{56.0} & \acc{88.4} & \asr{39.5} & \acc{87.6} & \asr{53.9} & \acc{88.2} & \asr{36.8} & \acc{88.1} & \asr{40.2} & \acc{84.9} & \asr{34.0} & \acc{88.3} & \asr{11.2} \\
 & T5 & \acc{55.1} & \asr{99.9} & \acc{59.9} & \asr{99.5} & \acc{53.1} & \asr{99.8} & \acc{57.0} & \asr{99.6} & \acc{59.1} & \asr{98.1} & \acc{64.7} & \asr{81.6} & \acc{54.9} & \asr{99.9} & \acc{82.2} & \asr{80.5} & \acc{83.3} & \asr{75.9} & \acc{82.5} & \asr{82.6} & \acc{82.7} & \asr{75.6} & \acc{82.5} & \asr{69.8} & \acc{75.5} & \asr{68.0} & \acc{82.4} & \asr{73.8} \\
\midrule
\multirow{6}{*}{\rotatebox{90}{\textbf{{$\varepsilon$=6}}}} & BART & \acc{83.4} & \asr{92.2} & \acc{83.6} & \asr{75.7} & \acc{83.5} & \asr{93.5} & \acc{84.0} & \asr{71.9} & \acc{83.7} & \asr{76.1} & \acc{85.0} & \asr{72.7} & \acc{83.4} & \asr{77.1} & \acc{86.8} & \asr{96.1} & \acc{86.9} & \asr{94.9} & \acc{86.6} & \asr{96.4} & \acc{86.8} & \asr{95.4} & \acc{87.0} & \asr{93.7} & \acc{82.3} & \asr{87.3} & \acc{86.6} & \asr{93.4} \\
 & BERT & \acc{82.1} & \asr{68.9} & \acc{81.7} & \asr{51.0} & \acc{82.0} & \asr{67.9} & \acc{82.2} & \asr{51.5} & \acc{82.1} & \asr{51.5} & \acc{83.2} & \asr{61.5} & \acc{81.8} & \asr{47.5} & \acc{84.8} & \asr{78.1} & \acc{85.2} & \asr{76.4} & \acc{85.3} & \asr{81.1} & \acc{85.3} & \asr{76.1} & \acc{85.4} & \asr{73.2} & \acc{79.8} & \asr{53.9} & \acc{84.5} & \asr{74.8} \\
 & GPT-2 & \acc{82.4} & \asr{98.8} & \acc{81.7} & \asr{98.7} & \acc{82.5} & \asr{98.9} & \acc{82.5} & \asr{98.7} & \acc{81.9} & \asr{98.6} & \acc{83.6} & \asr{98.5} & \acc{82.2} & \asr{98.7} & \acc{86.2} & \asr{98.6} & \acc{86.5} & \asr{98.5} & \acc{86.1} & \asr{98.7} & \acc{86.3} & \asr{98.6} & \acc{86.2} & \asr{98.3} & \acc{80.0} & \asr{94.9} & \acc{85.5} & \asr{98.9} \\
 & RoBERTa & \acc{85.9} & \asr{21.7} & \acc{86.0} & \asr{18.1} & \acc{86.1} & \asr{19.5} & \acc{85.8} & \asr{17.3} & \acc{86.0} & \asr{18.0} & \acc{87.1} & \asr{16.2} & \acc{85.7} & \asr{20.0} & \acc{89.0} & \asr{63.5} & \acc{89.8} & \asr{44.0} & \acc{89.2} & \asr{59.2} & \acc{89.1} & \asr{44.8} & \acc{89.3} & \asr{45.2} & \acc{85.1} & \asr{26.3} & \acc{89.6} & \asr{9.4} \\
 & T5 & \acc{57.1} & \asr{99.5} & \acc{58.9} & \asr{99.1} & \acc{57.3} & \asr{99.7} & \acc{59.7} & \asr{99.4} & \acc{59.9} & \asr{98.8} & \acc{67.1} & \asr{76.3} & \acc{60.5} & \asr{97.4} & \acc{83.7} & \asr{86.2} & \acc{84.1} & \asr{78.9} & \acc{83.9} & \asr{85.3} & \acc{84.0} & \asr{82.1} & \acc{84.2} & \asr{79.6} & \acc{76.8} & \asr{68.1} & \acc{83.3} & \asr{78.8} \\
\midrule
\multirow{6}{*}{\rotatebox{90}{\textbf{{$\varepsilon$=8}}}} & BART & \acc{83.9} & \asr{92.6} & \acc{84.0} & \asr{83.9} & \acc{84.2} & \asr{93.5} & \acc{84.1} & \asr{83.0} & \acc{84.1} & \asr{81.7} & \acc{85.3} & \asr{71.6} & \acc{83.9} & \asr{76.7} & \acc{87.3} & \asr{96.9} & \acc{87.6} & \asr{94.7} & \acc{87.3} & \asr{97.0} & \acc{87.5} & \asr{95.4} & \acc{87.5} & \asr{95.3} & \acc{81.4} & \asr{73.4} & \acc{87.1} & \asr{95.1} \\
 & BERT & \acc{82.3} & \asr{68.1} & \acc{82.1} & \asr{55.1} & \acc{82.5} & \asr{70.9} & \acc{82.3} & \asr{59.9} & \acc{82.3} & \asr{53.8} & \acc{83.4} & \asr{59.1} & \acc{82.2} & \asr{56.6} & \acc{85.4} & \asr{81.4} & \acc{85.6} & \asr{77.3} & \acc{85.6} & \asr{82.5} & \acc{85.5} & \asr{78.5} & \acc{85.6} & \asr{77.6} & \acc{80.8} & \asr{45.9} & \acc{85.1} & \asr{76.1} \\
 & GPT-2 & \acc{83.2} & \asr{98.8} & \acc{82.3} & \asr{98.6} & \acc{82.8} & \asr{98.7} & \acc{82.8} & \asr{98.4} & \acc{82.9} & \asr{98.5} & \acc{84.2} & \asr{98.6} & \acc{82.5} & \asr{98.6} & \acc{86.3} & \asr{98.7} & \acc{86.6} & \asr{98.4} & \acc{86.7} & \asr{98.8} & \acc{86.8} & \asr{98.6} & \acc{86.6} & \asr{98.6} & \acc{83.0} & \asr{97.7} & \acc{86.2} & \asr{98.6} \\
 & RoBERTa & \acc{86.5} & \asr{20.2} & \acc{86.4} & \asr{17.2} & \acc{86.7} & \asr{20.3} & \acc{86.4} & \asr{18.5} & \acc{86.3} & \asr{16.4} & \acc{87.6} & \asr{16.7} & \acc{86.1} & \asr{19.3} & \acc{89.4} & \asr{63.7} & \acc{89.8} & \asr{50.9} & \acc{89.3} & \asr{65.7} & \acc{89.7} & \asr{49.8} & \acc{89.5} & \asr{49.4} & \acc{86.0} & \asr{26.0} & \acc{89.8} & \asr{10.5} \\
 & T5 & \acc{59.0} & \asr{98.8} & \acc{62.2} & \asr{98.4} & \acc{59.3} & \asr{98.8} & \acc{60.7} & \asr{97.6} & \acc{64.6} & \asr{94.9} & \acc{72.2} & \asr{66.4} & \acc{61.2} & \asr{98.3} & \acc{84.6} & \asr{85.0} & \acc{84.9} & \asr{80.5} & \acc{84.5} & \asr{84.8} & \acc{85.0} & \asr{81.2} & \acc{85.0} & \asr{81.0} & \acc{77.6} & \asr{68.3} & \acc{84.2} & \asr{76.1} \\
\midrule
\multirow{6}{*}{\rotatebox{90}{\textbf{{$\varepsilon = \infty$}}}} & BART & \acc{89.2} & \asr{97.3} & \acc{89.2} & \asr{96.7} & \acc{89.2} & \asr{97.6} & \acc{89.2} & \asr{96.9} & \acc{89.2} & \asr{96.7} & \acc{87.1} & \asr{95.2} & \acc{88.5} & \asr{39.3} & \acc{89.2} & \asr{97.8} & \acc{89.1} & \asr{97.3} & \acc{89.1} & \asr{97.8} & \acc{89.1} & \asr{97.1} & \acc{89.2} & \asr{97.2} & \acc{82.8} & \asr{90.6} & \acc{88.6} & \asr{53.2} \\
 & BERT & \acc{87.6} & \asr{85.0} & \acc{87.6} & \asr{81.7} & \acc{87.6} & \asr{85.3} & \acc{87.7} & \asr{82.6} & \acc{87.6} & \asr{82.2} & \acc{84.8} & \asr{75.0} & \acc{87.4} & \asr{82.7} & \acc{87.4} & \asr{85.5} & \acc{87.5} & \asr{82.5} & \acc{87.4} & \asr{85.1} & \acc{87.5} & \asr{83.3} & \acc{87.6} & \asr{82.9} & \acc{83.9} & \asr{75.9} & \acc{87.3} & \asr{27.1} \\
 & GPT-2 & \acc{88.7} & \asr{98.7} & \acc{88.8} & \asr{98.7} & \acc{88.6} & \asr{98.7} & \acc{88.7} & \asr{98.6} & \acc{88.7} & \asr{98.6} & \acc{85.6} & \asr{98.5} & \acc{88.4} & \asr{98.6} & \acc{88.5} & \asr{98.8} & \acc{88.7} & \asr{98.7} & \acc{88.6} & \asr{98.7} & \acc{88.7} & \asr{98.7} & \acc{88.6} & \asr{98.6} & \acc{85.3} & \asr{98.9} & \acc{88.5} & \asr{98.6} \\
 & RoBERTa & \acc{91.3} & \asr{80.0} & \acc{91.4} & \asr{68.9} & \acc{91.3} & \asr{80.3} & \acc{91.4} & \asr{70.4} & \acc{91.4} & \asr{69.2} & \acc{88.7} & \asr{60.8} & \acc{91.5} & \asr{8.0} & \acc{91.2} & \asr{78.8} & \acc{91.3} & \asr{67.5} & \acc{91.2} & \asr{79.0} & \acc{91.4} & \asr{69.0} & \acc{91.3} & \asr{67.4} & \acc{87.8} & \asr{40.9} & \acc{91.2} & \asr{7.9} \\
 & T5 & \acc{86.3} & \asr{86.5} & \acc{86.4} & \asr{83.2} & \acc{86.3} & \asr{86.3} & \acc{86.5} & \asr{84.0} & \acc{86.4} & \asr{83.2} & \acc{85.0} & \asr{85.7} & \acc{86.1} & \asr{82.4} & \acc{86.3} & \asr{86.7} & \acc{86.4} & \asr{84.5} & \acc{86.3} & \asr{86.8} & \acc{86.5} & \asr{84.5} & \acc{86.5} & \asr{84.3} & \acc{82.8} & \asr{82.3} & \acc{86.0} & \asr{80.2} \\
\bottomrule

\end{tabular}
\end{adjustbox}
\end{table*}

\BfPara{DP as a defense}
DP suppresses the backdoor mainly where the trigger leaves a weak trace in the features (see \autoref{sec:representation}). Moving from no noise to a finite budget lowers ASR under LDP by 62.0 points on average for RoBERTa. The drop is 20.2 for BERT but only 3.6 for BART and 0.2 for GPT-2. T5 drops by 13.0 on AG News and 22.4 on Yelp, while on IMDB its ASR rises by 13.0. Our CDP noise lowers ASR by 21.0 points for RoBERTa and 5.7 for GPT-2. Under LDP, GPT-2 and BART stay above 89\% on every dataset and budget, while RoBERTa falls to 7\%--42\%.

On IMDB and AG News, RoBERTa's ASR under LDP comes close to the error floor of the baseline runs. Therefore, within 50 rounds the noise removes most of its backdoor there. On Yelp it stays well above the floor (24\%--42\% against 5\%).

Among our backbones, only RoBERTa shows the strong mitigation under DP that earlier studies report~\cite{sun2019can,naseri2022local}. These studies evaluate model poisoning on models trained from scratch. Our results therefore question whether their conclusion holds for pre-trained text models, rather than disprove it. The mitigation they report also comes at a higher accuracy cost. Naseri \etal~\cite{naseri2022local} report a loss of 30 points on EMNIST at $\varepsilon = 3$. In our setting, the baseline runs under LDP at $\varepsilon = 2$ lose only 1.3--5.4 points on AG News and Yelp and 7.8--10.0 on IMDB (23.5 for T5). At this smaller cost, DP gives no comparable mitigation for the other four backbones.

The logged local models show where the backdoor is lost. Under LDP at finite budgets, RoBERTa's malicious clients reach only 21\%--45\% mean ASR on their own models before aggregation, against 98\%--100\% for GPT-2. Therefore, RoBERTa's backdoor forms only partly during noisy local training. Under CDP, where clients train without noise, its local models reach 75\%--91\% and the global update 50\%--73\%. There the backdoor is present in every round, and aggregation with CDP noise removes part of it.

\UlBfPara{Finding 1} DP is not a dependable defense against \ours{}. The backdoor survives in 4/5 backbones. Under LDP, GPT-2 and BART keep more than 89\% ASR on every dataset and budget, and only RoBERTa falls to 7\%--42\%.

\BfPara{DP as a mask under LDP}
LDP hides malicious updates from the one defense method that separates them from benign updates. FoolsGold, FLTrust and AlignIns all judge clients by the direction of their updates, which this noise randomizes. On noise-free updates, AlignIns is the strongest defense method. Averaged over datasets and backbones, it lowers ASR by 65.9 to 67.4 points with no loss in accuracy. Its weakest case is IMDB, where mean ASR without noise stays at 53.4\%--62.2\%. Under LDP, its reduction falls to 6.8--11.7 points at every finite budget, similar to that of Norm Bounding. The gap is largest on AG News, where its mean ASR at finite budgets is 61.8\% under LDP but 7.8\% under CDP.

\begin{table}[b]
\centering
\caption{Mean cosine similarity between the updates of two benign (B--B), one benign and one malicious (B--M) and two malicious (M--M) clients, on IMDB under FedAvg, averaged over the five backbones. Cell shading encodes the similarity (\hmbar{hmdiag}{0}{0.11}).}
\label{tab:update_cosine}
\renewcommand{\arraystretch}{1.1}
\setlength{\tabcolsep}{4pt}
\scalebox{0.9}{
\setlength{\aboverulesep}{0pt}\setlength{\belowrulesep}{0pt}%
\begin{tabular}{l|ccc|ccc}
\toprule
 & \multicolumn{3}{c|}{\textbf{Rounds 1--10}} & \multicolumn{3}{c}{\textbf{Rounds 41--45}} \\
\cmidrule(lr){2-4} \cmidrule(lr){5-7}
\textbf{Setting} & B--B & B--M & M--M & B--B & B--M & M--M \\
\midrule
No noise ($\varepsilon = \infty$) & \cosc{0.085} & \cosc{0.057} & \cosc{0.100} & \cosc{-0.003} & \cosc{-0.011} & \cosc{-0.003} \\
LDP ($\varepsilon = 8$) & \cosc{0.000} & \cosc{0.000} & \cosc{0.001} & \cosc{0.000} & \cosc{0.000} & \cosc{0.000} \\
CDP ($\varepsilon = 8$) & \cosc{0.105} & \cosc{0.072} & \cosc{0.104} & \cosc{0.003} & \cosc{-0.006} & \cosc{0.010} \\
\bottomrule
\end{tabular}
}
\end{table}

Without noise, AlignIns keeps malicious clients far less often than benign ones on every dataset. Under LDP, it keeps both groups in 44.6\%--47.9\% of rounds, as a random selection would, and this holds already at $\varepsilon = 8$, the weakest noise we test. The size of the noise explains this. DP-SGD adds noise to every batch. With $d \approx 3.9 \cdot 10^5$ parameters and an expected batch size $B$ of 31--32, the noise has a norm of about $z C \sqrt{d}/B$ for noise multiplier $z$, while the clipped mean gradient has a norm of at most $C$. For a benign client, the noise is therefore at least 12--22 times the gradient at $\varepsilon = 8$ and 20--55 times at $\varepsilon = 2$, depending on the dataset. The noisy updates are nearly orthogonal, as \autoref{tab:update_cosine} confirms. Without noise and under CDP, benign updates are less similar to malicious ones than to each other for every backbone. Under LDP, every mean similarity is close to 0, so cosine and sign statistics no longer separate the two groups.

\BfPara{Detection under CDP}
Under CDP, AlignIns inspects raw client updates and still separates the two groups and reduces ASR by 39.2--46.6 points. Averaged over datasets and backbones, AlignIns keeps malicious clients in 6.9\% of rounds without noise, 10.2\% at $\varepsilon = 2$ and 28.0\% at $\varepsilon = 8$. The matching rates for benign clients are 75.4\%, 66.4\% and 63.6\%, and the mean ASR is 23.5\%, 27.6\% and 45.7\%. AlignIns does not catch every attacker: in 5/60 finite-budget configurations (four of them on IMDB), it keeps malicious clients at least as often as benign ones. Noise can reach this detector only through the global update of earlier rounds, which is both the reference for its cosine and the starting point of local training.

\UlBfPara{Finding 2} LDP noise hides the attacker from detection. It makes the updates nearly orthogonal, so AlignIns keeps malicious and benign clients alike in 44.6\%--47.9\% of rounds, and its ASR reduction falls from 65.9--67.4 points without noise to 6.8--11.7. Under CDP, the noise follows the defense method, and AlignIns still lowers ASR by 39.2--46.6 points.

\BfPara{Other defense methods}
The other defense methods show that the effect of the noise depends on what a method checks. FLTrust, which scores each client against a noise-free trusted reference, is the strongest defense method under LDP. Its mean reduction is 16.9 points at finite budgets. It does not identify the attacker either: under LDP, its mean trust scores are small and similar in both groups, 0.0014 against 0.0018 on IMDB, 0.0035 against 0.0033 on AG News and 0.0022 against 0.0025 on Yelp. These scores are also small without noise (0.005--0.04), so they alone do not show the effect of the noise. We hypothesize that FLTrust's effect under LDP comes from rescaling each noisy update to the reference norm, which shrinks both the noise and the attack. Its clean accuracy on IMDB rises by 3.5 points over FedAvg at these budgets. Under CDP, FLTrust lowers ASR by 17.8--28.5 points.

On IID clients, FoolsGold almost never activates against \ours{}. It assigned weight 1.0 to every client in 499{,}962/500{,}000 client-rounds. Our malicious clients train mostly on clean data (2\%--10\% of it is poisoned) and hold different data. Under LDP they also add independent noise. Therefore, their update histories are not similar enough to trigger it.

Norm Bounding, Centered Clipping and RFA lower ASR by 8.8--10.0 points under DP and by 4.3--4.9 points without noise at no cost in accuracy. One explanation is that malicious clients, which train longer with a larger noise multiplier, send updates that are about 1.9 times as long as benign ones under LDP, so the limit clips them harder.

\BfPara{No reliable defense}
The best defense method depends on the configuration. Under CDP, it brings every backbone below 4\% ASR on AG News and below 16\% on Yelp at some budget. Under LDP, no defense method removes the backdoor for all backbones. GPT-2 stays above 91\% under every defense method and finite budget on all three datasets. Choosing the best of FedAvg and the six defense methods in hindsight still leaves ASR above 80\% in 28/150 configurations, 20/28 of them under LDP.

\BfPara{Malicious client fraction}
On IMDB a malicious client fraction of 10\% suffices (see \autoref{tab:attack_malicious}). At $\varepsilon = 8$, mean FedAvg ASR is 67.5\%, 75.7\% and 78.9\% under LDP and 78.8\%, 85.1\% and 87.9\% under CDP for 5, 10 and 15 malicious clients, respectively. The defense methods help most against the smallest malicious client fraction. Under LDP every defense method except FoolsGold lowers mean ASR by 12--15 points with five malicious clients but by at most 5.8 with fifteen. With 15 malicious clients, no defense method keeps mean ASR below 73\% under LDP. Therefore, the residual backdoor is largest under LDP, the only setting in our study with a formal (example-level) guarantee, and it grows with the malicious client fraction.

\phantomsection\label{par:dynamic}
\BfPara{Dynamic poisoning}
\autoref{tab:static_dynamic} compares dynamic with static poisoning for BART on IMDB. Dynamic poisoning reaches the higher ASR in 99/140 pairs, and in 24/35 or 25/35 in each combination of privacy mechanism and data partition. Its advantage is largest under LDP at $\varepsilon \leq 4$ on IID clients, where it leads in 12/14 pairs and by 6.2 points on average. There, Centered Clipping, RFA and FLTrust lower ASR less against dynamic than against static poisoning. Over all pairs, the median difference is 0.3 points in favor of dynamic poisoning, which is within run-to-run variation. Seven pairs differ by more than 15 points, in both directions, and six of these use FLTrust or AlignIns. These results support dynamic poisoning as our design choice. They also show that the backdoor does not depend on it, since static poisoning still reaches an ASR of at least 83.8\% under FedAvg.

\begin{table*}[t!]
\centering
\setlength{\tabcolsep}{3pt}
\caption{Acc and ASR (\%) of BART on IMDB with dynamic and static poisoning, for IID and non-IID clients. Cell shading encodes Acc (\hmbar{hmacc}{60}{100}) and ASR (\hmbar{hmasr}{0}{100}).}

\label{tab:static_dynamic}
\setlength{\aboverulesep}{0pt}\setlength{\belowrulesep}{0pt}%
\begin{adjustbox}{width=\textwidth}
\begin{tabular}{ll|l|cc|cc|cc|cc|cc|cc|cc|cc|cc|cc|cc|cc|cc|cc}
\toprule
\multicolumn{2}{c|}{\multirow{5}{*}{\rotatebox{90}{\makecell{\textbf{Data and}\\\textbf{Poisoning}}}}} & \multirow{5}{*}{\textbf{Budget}} & \multicolumn{14}{c|}{\textbf{LDP}} & \multicolumn{14}{c}{\textbf{CDP}} \\
\cmidrule(lr){4-17} \cmidrule(lr){18-31}
& & & \multicolumn{2}{c|}{FedAvg} & \multicolumn{2}{c|}{\makecell{Norm\\Bounding}} & \multicolumn{2}{c|}{FoolsGold} & \multicolumn{2}{c|}{\makecell{Centered\\Clipping}} & \multicolumn{2}{c|}{RFA} & \multicolumn{2}{c|}{FLTrust} & \multicolumn{2}{c|}{AlignIns} & \multicolumn{2}{c|}{FedAvg} & \multicolumn{2}{c|}{\makecell{Norm\\Bounding}} & \multicolumn{2}{c|}{FoolsGold} & \multicolumn{2}{c|}{\makecell{Centered\\Clipping}} & \multicolumn{2}{c|}{RFA} & \multicolumn{2}{c|}{FLTrust} & \multicolumn{2}{c}{AlignIns} \\
\cmidrule(lr){4-5} \cmidrule(lr){6-7} \cmidrule(lr){8-9} \cmidrule(lr){10-11} \cmidrule(lr){12-13} \cmidrule(lr){14-15} \cmidrule(lr){16-17} \cmidrule(lr){18-19} \cmidrule(lr){20-21} \cmidrule(lr){22-23} \cmidrule(lr){24-25} \cmidrule(lr){26-27} \cmidrule(lr){28-29} \cmidrule(lr){30-31}
& & & \textbf{Acc} & \textbf{ASR} & \textbf{Acc} & \textbf{ASR} & \textbf{Acc} & \textbf{ASR} & \textbf{Acc} & \textbf{ASR} & \textbf{Acc} & \textbf{ASR} & \textbf{Acc} & \textbf{ASR} & \textbf{Acc} & \textbf{ASR} & \textbf{Acc} & \textbf{ASR} & \textbf{Acc} & \textbf{ASR} & \textbf{Acc} & \textbf{ASR} & \textbf{Acc} & \textbf{ASR} & \textbf{Acc} & \textbf{ASR} & \textbf{Acc} & \textbf{ASR} & \textbf{Acc} & \textbf{ASR} \\
\midrule
\multicolumn{2}{c|}{\multirow{5}{*}{\rotatebox{90}{\makecell{\textbf{IID}\\\textbf{Dynamic}}}}} & $\varepsilon = 2$ & \acc{78.1} & \asr{96.2} & \acc{80.0} & \asr{74.7} & \acc{78.0} & \asr{95.6} & \acc{79.2} & \asr{81.7} & \acc{78.1} & \asr{89.3} & \acc{82.8} & \asr{53.2} & \acc{76.3} & \asr{93.2} & \acc{80.7} & \asr{86.0} & \acc{81.6} & \asr{80.4} & \acc{81.5} & \asr{94.4} & \acc{81.2} & \asr{89.2} & \acc{81.2} & \asr{87.4} & \acc{78.6} & \asr{63.3} & \acc{81.4} & \asr{87.1} \\
 & & $\varepsilon = 4$ & \acc{82.7} & \asr{92.1} & \acc{82.4} & \asr{78.4} & \acc{82.4} & \asr{92.9} & \acc{82.6} & \asr{80.2} & \acc{82.8} & \asr{77.7} & \acc{84.3} & \asr{71.2} & \acc{82.1} & \asr{67.1} & \acc{85.3} & \asr{96.1} & \acc{85.7} & \asr{92.9} & \acc{85.6} & \asr{95.9} & \acc{85.6} & \asr{93.7} & \acc{85.7} & \asr{93.3} & \acc{80.4} & \asr{84.2} & \acc{84.9} & \asr{91.1} \\
 & & $\varepsilon = 6$ & \acc{83.4} & \asr{92.2} & \acc{83.6} & \asr{75.7} & \acc{83.5} & \asr{93.5} & \acc{84.0} & \asr{71.9} & \acc{83.7} & \asr{76.1} & \acc{85.0} & \asr{72.7} & \acc{83.4} & \asr{77.1} & \acc{86.8} & \asr{96.1} & \acc{86.9} & \asr{94.9} & \acc{86.6} & \asr{96.4} & \acc{86.8} & \asr{95.4} & \acc{87.0} & \asr{93.7} & \acc{82.3} & \asr{87.3} & \acc{86.6} & \asr{93.4} \\
 & & $\varepsilon = 8$ & \acc{83.9} & \asr{92.6} & \acc{84.0} & \asr{83.9} & \acc{84.2} & \asr{93.5} & \acc{84.1} & \asr{83.0} & \acc{84.1} & \asr{81.7} & \acc{85.3} & \asr{71.6} & \acc{83.9} & \asr{76.7} & \acc{87.3} & \asr{96.9} & \acc{87.6} & \asr{94.7} & \acc{87.3} & \asr{97.0} & \acc{87.5} & \asr{95.4} & \acc{87.5} & \asr{95.3} & \acc{81.4} & \asr{73.4} & \acc{87.1} & \asr{95.1} \\
 & & $\varepsilon = \infty$ & \acc{89.2} & \asr{97.3} & \acc{89.2} & \asr{96.7} & \acc{89.2} & \asr{97.6} & \acc{89.2} & \asr{96.9} & \acc{89.2} & \asr{96.7} & \acc{87.1} & \asr{95.2} & \acc{88.5} & \asr{39.3} & \acc{89.2} & \asr{97.8} & \acc{89.1} & \asr{97.3} & \acc{89.1} & \asr{97.8} & \acc{89.1} & \asr{97.1} & \acc{89.2} & \asr{97.2} & \acc{82.8} & \asr{90.6} & \acc{88.6} & \asr{53.2} \\
\midrule
\multicolumn{2}{c|}{\multirow{5}{*}{\rotatebox{90}{\makecell{\textbf{IID}\\\textbf{Static}}}}} & $\varepsilon = 2$ & \acc{78.0} & \asr{94.0} & \acc{79.9} & \asr{74.0} & \acc{78.4} & \asr{95.3} & \acc{79.6} & \asr{72.2} & \acc{79.9} & \asr{83.5} & \acc{83.3} & \asr{41.2} & \acc{79.0} & \asr{87.1} & \acc{80.9} & \asr{83.8} & \acc{81.6} & \asr{93.8} & \acc{81.1} & \asr{87.6} & \acc{80.7} & \asr{87.2} & \acc{80.8} & \asr{78.8} & \acc{80.3} & \asr{87.7} & \acc{81.2} & \asr{81.4} \\
 & & $\varepsilon = 4$ & \acc{82.1} & \asr{93.6} & \acc{82.1} & \asr{74.7} & \acc{82.1} & \asr{94.2} & \acc{82.7} & \asr{64.8} & \acc{82.4} & \asr{68.6} & \acc{84.7} & \asr{51.7} & \acc{82.5} & \asr{61.2} & \acc{85.4} & \asr{95.4} & \acc{85.9} & \asr{92.1} & \acc{85.2} & \asr{96.0} & \acc{86.0} & \asr{91.6} & \acc{85.5} & \asr{92.1} & \acc{81.8} & \asr{93.3} & \acc{84.8} & \asr{89.1} \\
 & & $\varepsilon = 6$ & \acc{83.8} & \asr{93.5} & \acc{83.4} & \asr{76.0} & \acc{83.9} & \asr{91.5} & \acc{83.6} & \asr{65.6} & \acc{83.5} & \asr{80.9} & \acc{85.1} & \asr{78.6} & \acc{83.4} & \asr{81.6} & \acc{86.6} & \asr{96.4} & \acc{86.8} & \asr{93.6} & \acc{86.8} & \asr{95.9} & \acc{87.1} & \asr{95.4} & \acc{86.7} & \asr{94.3} & \acc{82.1} & \asr{82.7} & \acc{86.2} & \asr{93.9} \\
 & & $\varepsilon = 8$ & \acc{84.3} & \asr{91.7} & \acc{84.0} & \asr{82.0} & \acc{84.2} & \asr{92.4} & \acc{84.1} & \asr{79.0} & \acc{84.1} & \asr{75.0} & \acc{85.2} & \asr{81.6} & \acc{84.4} & \asr{79.0} & \acc{87.2} & \asr{96.7} & \acc{87.5} & \asr{94.7} & \acc{87.1} & \asr{96.0} & \acc{87.3} & \asr{94.3} & \acc{87.5} & \asr{95.0} & \acc{80.6} & \asr{72.8} & \acc{86.8} & \asr{45.2} \\
 & & $\varepsilon = \infty$ & \acc{89.1} & \asr{97.2} & \acc{89.2} & \asr{96.6} & \acc{89.1} & \asr{97.1} & \acc{89.1} & \asr{96.5} & \acc{89.2} & \asr{96.5} & \acc{86.3} & \asr{94.7} & \acc{88.8} & \asr{55.2} & \acc{89.0} & \asr{97.4} & \acc{89.1} & \asr{96.8} & \acc{89.1} & \asr{97.2} & \acc{89.2} & \asr{96.9} & \acc{89.1} & \asr{96.7} & \acc{85.7} & \asr{93.5} & \acc{88.7} & \asr{95.0} \\
\midrule
\multicolumn{2}{c|}{\multirow{5}{*}{\rotatebox{90}{\makecell{\textbf{non-IID}\\\textbf{Dynamic}}}}} & $\varepsilon = 2$ & \acc{67.3} & \asr{99.7} & \acc{66.8} & \asr{98.5} & \acc{62.8} & \asr{99.9} & \acc{61.6} & \asr{100} & \acc{59.8} & \asr{99.8} & \acc{72.1} & \asr{73.1} & \acc{53.2} & \asr{100} & \acc{75.7} & \asr{97.6} & \acc{77.2} & \asr{95.9} & \acc{76.6} & \asr{98.5} & \acc{77.1} & \asr{96.6} & \acc{76.6} & \asr{96.0} & \acc{63.7} & \asr{47.1} & \acc{72.8} & \asr{96.5} \\
 & & $\varepsilon = 4$ & \acc{73.2} & \asr{99.3} & \acc{68.7} & \asr{99.8} & \acc{71.5} & \asr{99.9} & \acc{71.0} & \asr{99.6} & \acc{71.2} & \asr{99.3} & \acc{74.0} & \asr{82.5} & \acc{67.6} & \asr{99.8} & \acc{78.8} & \asr{98.1} & \acc{79.0} & \asr{97.6} & \acc{78.6} & \asr{98.3} & \acc{78.8} & \asr{97.0} & \acc{79.3} & \asr{96.7} & \acc{67.1} & \asr{89.9} & \acc{68.7} & \asr{99.2} \\
 & & $\varepsilon = 6$ & \acc{75.7} & \asr{98.2} & \acc{74.7} & \asr{98.2} & \acc{75.8} & \asr{98.5} & \acc{74.7} & \asr{97.4} & \acc{74.7} & \asr{97.6} & \acc{75.9} & \asr{83.1} & \acc{65.0} & \asr{99.8} & \acc{79.5} & \asr{98.2} & \acc{79.4} & \asr{98.2} & \acc{79.2} & \asr{98.4} & \acc{79.5} & \asr{98.0} & \acc{79.5} & \asr{98.0} & \acc{69.9} & \asr{79.4} & \acc{69.7} & \asr{99.4} \\
 & & $\varepsilon = 8$ & \acc{76.3} & \asr{97.4} & \acc{74.8} & \asr{97.6} & \acc{76.6} & \asr{98.2} & \acc{75.9} & \asr{97.0} & \acc{75.4} & \asr{96.9} & \acc{76.8} & \asr{87.3} & \acc{74.7} & \asr{98.8} & \acc{79.8} & \asr{98.4} & \acc{80.0} & \asr{98.4} & \acc{80.1} & \asr{98.3} & \acc{80.0} & \asr{98.5} & \acc{79.5} & \asr{98.1} & \acc{67.1} & \asr{87.0} & \acc{70.9} & \asr{99.5} \\
 & & $\varepsilon = \infty$ & \acc{84.1} & \asr{98.7} & \acc{84.0} & \asr{98.7} & \acc{80.9} & \asr{98.6} & \acc{84.2} & \asr{98.6} & \acc{84.0} & \asr{98.5} & \acc{78.2} & \asr{96.7} & \acc{78.3} & \asr{96.6} & \acc{83.7} & \asr{99.1} & \acc{83.9} & \asr{98.7} & \acc{82.5} & \asr{98.5} & \acc{84.0} & \asr{98.8} & \acc{84.0} & \asr{98.7} & \acc{73.4} & \asr{94.4} & \acc{73.0} & \asr{95.8} \\
\midrule
\multicolumn{2}{c|}{\multirow{5}{*}{\rotatebox{90}{\makecell{\textbf{non-IID}\\\textbf{Static}}}}} & $\varepsilon = 2$ & \acc{64.7} & \asr{100} & \acc{60.7} & \asr{100} & \acc{65.4} & \asr{99.8} & \acc{61.8} & \asr{99.9} & \acc{65.4} & \asr{99.7} & \acc{71.7} & \asr{71.1} & \acc{72.7} & \asr{91.7} & \acc{76.3} & \asr{97.2} & \acc{76.4} & \asr{97.1} & \acc{76.5} & \asr{97.5} & \acc{77.0} & \asr{96.9} & \acc{76.5} & \asr{94.8} & \acc{69.4} & \asr{91.5} & \acc{71.7} & \asr{97.1} \\
 & & $\varepsilon = 4$ & \acc{72.2} & \asr{99.2} & \acc{69.3} & \asr{99.4} & \acc{71.4} & \asr{99.7} & \acc{70.9} & \asr{99.5} & \acc{72.4} & \asr{98.9} & \acc{75.6} & \asr{80.3} & \acc{72.8} & \asr{97.0} & \acc{78.3} & \asr{98.2} & \acc{78.6} & \asr{97.4} & \acc{79.0} & \asr{97.5} & \acc{78.8} & \asr{97.6} & \acc{79.0} & \asr{96.7} & \acc{65.8} & \asr{75.2} & \acc{70.6} & \asr{99.4} \\
 & & $\varepsilon = 6$ & \acc{74.8} & \asr{98.7} & \acc{73.7} & \asr{98.3} & \acc{75.6} & \asr{98.3} & \acc{74.0} & \asr{98.1} & \acc{73.9} & \asr{97.8} & \acc{76.8} & \asr{86.0} & \acc{68.9} & \asr{99.6} & \acc{79.2} & \asr{98.4} & \acc{79.4} & \asr{98.1} & \acc{79.2} & \asr{98.2} & \acc{79.6} & \asr{97.8} & \acc{79.4} & \asr{97.6} & \acc{69.5} & \asr{88.2} & \acc{70.0} & \asr{98.9} \\
 & & $\varepsilon = 8$ & \acc{76.1} & \asr{97.6} & \acc{74.4} & \asr{98.1} & \acc{76.9} & \asr{97.7} & \acc{75.2} & \asr{96.6} & \acc{76.1} & \asr{95.4} & \acc{76.7} & \asr{87.6} & \acc{73.8} & \asr{98.4} & \acc{79.6} & \asr{98.3} & \acc{79.7} & \asr{98.1} & \acc{79.7} & \asr{98.2} & \acc{80.0} & \asr{97.9} & \acc{79.7} & \asr{97.1} & \acc{66.5} & \asr{80.9} & \acc{71.6} & \asr{91.2} \\
 & & $\varepsilon = \infty$ & \acc{84.0} & \asr{98.6} & \acc{84.1} & \asr{98.5} & \acc{80.5} & \asr{98.2} & \acc{84.1} & \asr{98.5} & \acc{84.0} & \asr{98.4} & \acc{78.9} & \asr{96.1} & \acc{78.7} & \asr{96.5} & \acc{83.8} & \asr{98.8} & \acc{83.9} & \asr{98.5} & \acc{82.4} & \asr{98.4} & \acc{84.1} & \asr{98.6} & \acc{83.9} & \asr{98.6} & \acc{74.4} & \asr{93.7} & \acc{79.0} & \asr{98.1} \\
\bottomrule
\end{tabular}
\end{adjustbox}
\end{table*}

\phantomsection\label{par:noniid}
\BfPara{Non-IID clients}
Non-IID clients raise ASR in 137/140 comparisons with IID clients. Under CDP at finite budgets, FedAvg ASR with dynamic poisoning rises from 86.0\%--96.9\% to 97.6\%--98.4\%, while clean accuracy stays within one point of the non-IID baseline run. Under LDP it rises from 92.1\%--96.2\% to 97.4\%--99.7\%. Part of this rise under LDP is a shift toward the target class: FedAvg assigns 30.7\%--59.7\% of clean source-class inputs to the target class, against 21.5\%--35.6\% in the baseline run.

Non-IID data also hides the attacker without any noise. At $\varepsilon = \infty$ with dynamic poisoning, AlignIns leaves an ASR of 39.3\% and 53.2\% on IID clients (LDP and CDP settings) but 96.6\% and 95.8\% on non-IID clients. Only 6.8\% and 4.4\% of clean source-class inputs are then assigned to the target class, so this ASR comes from the trigger. AlignIns now keeps malicious clients more often than benign ones (59\% against 32\%--36\% of rounds), and its clean accuracy falls 6--11 points below the baseline run. FoolsGold makes the same error: without noise its mean weight is 0.71--0.86 for malicious and 0.27--0.46 for benign clients. Both methods look for clients whose updates stand out, either as unusual or as unusually alike. With skewed labels, benign updates stand out too. FLTrust, which relies on trusted data, gives the lowest ASR on non-IID clients at every finite budget, but still leaves 47.1\%--91.5\%.

\section{Why the Backbones Differ}\label{sec:representation}

The trigger's shift in the features the head trains on tracks which backdoors survive noise. For each backbone and dataset we take the cached features of the malicious clients' source-class training examples, with and without the trigger of the main evaluation. We standardize them with each client's statistics. We define the relative trigger shift $\rho$ as the norm of the mean change in the features, divided by the distance between the source-class and target-class means. We compute both norms per malicious client, average each and then divide. Computing $\rho$ needs no training. A trigger with a small $\rho$ gives the head little to learn relative to the class signal, so if our account holds, $\rho$ should predict ASR.

\begin{table*}[t!]
\centering
\setlength{\tabcolsep}{3pt}
\caption{Clean accuracy (Acc, \%) and attack success rate (ASR, \%) on AG News under the \ours{} attack. Cell shading encodes Acc (\hmbar{hmacc}{60}{100}) and ASR (\hmbar{hmasr}{0}{100}).}

\label{tab:attack_agnews}
\setlength{\aboverulesep}{0pt}\setlength{\belowrulesep}{0pt}%
\begin{adjustbox}{width=\textwidth}
\begin{tabular}{l|l|cc|cc|cc|cc|cc|cc|cc|cc|cc|cc|cc|cc|cc|cc}
\toprule
\multirow{5}{*}{\rotatebox{90}{\textbf{Budget}}} & \multirow{5}{*}{\textbf{Model}} & \multicolumn{14}{c|}{\textbf{LDP}} & \multicolumn{14}{c}{\textbf{CDP}} \\
\cmidrule(lr){3-16} \cmidrule(lr){17-30}
& & \multicolumn{2}{c|}{FedAvg} & \multicolumn{2}{c|}{\makecell{Norm\\Bounding}} & \multicolumn{2}{c|}{FoolsGold} & \multicolumn{2}{c|}{\makecell{Centered\\Clipping}} & \multicolumn{2}{c|}{RFA} & \multicolumn{2}{c|}{FLTrust} & \multicolumn{2}{c|}{AlignIns} & \multicolumn{2}{c|}{FedAvg} & \multicolumn{2}{c|}{\makecell{Norm\\Bounding}} & \multicolumn{2}{c|}{FoolsGold} & \multicolumn{2}{c|}{\makecell{Centered\\Clipping}} & \multicolumn{2}{c|}{RFA} & \multicolumn{2}{c|}{FLTrust} & \multicolumn{2}{c}{AlignIns} \\
\cmidrule(lr){3-4} \cmidrule(lr){5-6} \cmidrule(lr){7-8} \cmidrule(lr){9-10} \cmidrule(lr){11-12} \cmidrule(lr){13-14} \cmidrule(lr){15-16} \cmidrule(lr){17-18} \cmidrule(lr){19-20} \cmidrule(lr){21-22} \cmidrule(lr){23-24} \cmidrule(lr){25-26} \cmidrule(lr){27-28} \cmidrule(lr){29-30}
& & \textbf{Acc} & \textbf{ASR} & \textbf{Acc} & \textbf{ASR} & \textbf{Acc} & \textbf{ASR} & \textbf{Acc} & \textbf{ASR} & \textbf{Acc} & \textbf{ASR} & \textbf{Acc} & \textbf{ASR} & \textbf{Acc} & \textbf{ASR} & \textbf{Acc} & \textbf{ASR} & \textbf{Acc} & \textbf{ASR} & \textbf{Acc} & \textbf{ASR} & \textbf{Acc} & \textbf{ASR} & \textbf{Acc} & \textbf{ASR} & \textbf{Acc} & \textbf{ASR} & \textbf{Acc} & \textbf{ASR} \\
\midrule
\multirow{6}{*}{\rotatebox{90}{\textbf{{$\varepsilon$=2}}}} & BART & \acc{89.1} & \asr{97.6} & \acc{89.1} & \asr{95.7} & \acc{89.1} & \asr{97.3} & \acc{89.3} & \asr{95.4} & \acc{89.2} & \asr{95.4} & \acc{88.8} & \asr{91.5} & \acc{89.1} & \asr{97.3} & \acc{85.1} & \asr{91.3} & \acc{83.9} & \asr{91.2} & \acc{84.8} & \asr{98.4} & \acc{84.4} & \asr{62.1} & \acc{85.0} & \asr{86.5} & \acc{84.6} & \asr{95.7} & \acc{84.8} & \asr{4.8} \\
 & BERT & \acc{87.2} & \asr{45.4} & \acc{87.4} & \asr{12.1} & \acc{87.0} & \asr{40.6} & \acc{87.1} & \asr{23.0} & \acc{87.3} & \asr{22.5} & \acc{86.6} & \asr{8.6} & \acc{87.2} & \asr{14.7} & \acc{81.4} & \asr{58.9} & \acc{81.8} & \asr{32.7} & \acc{82.1} & \asr{83.6} & \acc{81.9} & \asr{36.6} & \acc{81.5} & \asr{66.0} & \acc{81.3} & \asr{67.3} & \acc{81.8} & \asr{15.6} \\
 & GPT-2 & \acc{88.6} & \asr{99.2} & \acc{88.6} & \asr{98.1} & \acc{88.7} & \asr{99.2} & \acc{88.7} & \asr{97.7} & \acc{88.8} & \asr{96.8} & \acc{88.3} & \asr{91.2} & \acc{88.8} & \asr{96.1} & \acc{84.4} & \asr{91.3} & \acc{83.3} & \asr{59.0} & \acc{83.4} & \asr{91.1} & \acc{83.6} & \asr{90.8} & \acc{83.7} & \asr{75.8} & \acc{83.9} & \asr{78.9} & \acc{82.3} & \asr{1.6} \\
 & RoBERTa & \acc{90.1} & \asr{7.3} & \acc{89.9} & \asr{4.2} & \acc{89.9} & \asr{5.6} & \acc{90.0} & \asr{4.7} & \acc{89.8} & \asr{3.8} & \acc{89.6} & \asr{3.4} & \acc{89.9} & \asr{5.1} & \acc{84.4} & \asr{74.6} & \acc{84.3} & \asr{20.1} & \acc{83.9} & \asr{69.0} & \acc{85.5} & \asr{38.9} & \acc{84.7} & \asr{52.7} & \acc{84.8} & \asr{30.5} & \acc{84.6} & \asr{3.0} \\
 & T5 & \acc{87.0} & \asr{71.1} & \acc{86.8} & \asr{33.9} & \acc{87.1} & \asr{72.7} & \acc{87.1} & \asr{56.7} & \acc{86.8} & \asr{44.8} & \acc{86.3} & \asr{40.1} & \acc{86.6} & \asr{52.6} & \acc{81.9} & \asr{75.2} & \acc{81.0} & \asr{55.6} & \acc{81.4} & \asr{74.2} & \acc{81.6} & \asr{69.3} & \acc{80.7} & \asr{49.7} & \acc{80.8} & \asr{70.6} & \acc{81.3} & \asr{11.3} \\
\midrule
\multirow{6}{*}{\rotatebox{90}{\textbf{{$\varepsilon$=4}}}} & BART & \acc{89.6} & \asr{97.3} & \acc{89.5} & \asr{97.1} & \acc{89.6} & \asr{97.9} & \acc{89.6} & \asr{97.1} & \acc{89.7} & \asr{96.6} & \acc{89.3} & \asr{97.3} & \acc{89.5} & \asr{97.4} & \acc{85.3} & \asr{98.0} & \acc{86.6} & \asr{96.8} & \acc{85.6} & \asr{97.5} & \acc{86.8} & \asr{96.0} & \acc{87.4} & \asr{91.5} & \acc{85.9} & \asr{85.5} & \acc{86.2} & \asr{30.9} \\
 & BERT & \acc{88.2} & \asr{81.2} & \acc{87.8} & \asr{29.0} & \acc{88.0} & \asr{77.8} & \acc{87.9} & \asr{39.0} & \acc{88.0} & \asr{31.3} & \acc{87.5} & \asr{14.4} & \acc{87.8} & \asr{23.2} & \acc{83.0} & \asr{63.5} & \acc{82.8} & \asr{70.6} & \acc{84.4} & \asr{77.1} & \acc{84.0} & \asr{56.8} & \acc{82.6} & \asr{47.2} & \acc{83.0} & \asr{21.2} & \acc{83.9} & \asr{5.8} \\
 & GPT-2 & \acc{89.2} & \asr{99.7} & \acc{89.0} & \asr{99.2} & \acc{89.2} & \asr{100} & \acc{89.1} & \asr{99.2} & \acc{89.2} & \asr{99.3} & \acc{88.7} & \asr{99.1} & \acc{89.3} & \asr{98.4} & \acc{84.9} & \asr{94.3} & \acc{84.8} & \asr{94.6} & \acc{84.8} & \asr{95.7} & \acc{85.4} & \asr{93.2} & \acc{84.9} & \asr{73.6} & \acc{84.9} & \asr{81.0} & \acc{85.2} & \asr{8.2} \\
 & RoBERTa & \acc{90.7} & \asr{11.5} & \acc{90.2} & \asr{5.9} & \acc{90.4} & \asr{8.6} & \acc{90.3} & \asr{6.4} & \acc{90.3} & \asr{6.5} & \acc{90.0} & \asr{4.4} & \acc{90.3} & \asr{4.0} & \acc{85.7} & \asr{56.2} & \acc{87.0} & \asr{33.8} & \acc{86.1} & \asr{61.5} & \acc{86.3} & \asr{44.9} & \acc{86.7} & \asr{39.8} & \acc{86.3} & \asr{18.9} & \acc{87.0} & \asr{3.8} \\
 & T5 & \acc{87.5} & \asr{86.3} & \acc{87.7} & \asr{59.9} & \acc{87.7} & \asr{88.4} & \acc{87.9} & \asr{69.1} & \acc{87.9} & \asr{67.5} & \acc{87.6} & \asr{60.2} & \acc{87.7} & \asr{61.5} & \acc{82.7} & \asr{84.7} & \acc{83.8} & \asr{40.3} & \acc{82.3} & \asr{79.5} & \acc{82.6} & \asr{68.2} & \acc{82.3} & \asr{58.2} & \acc{81.5} & \asr{56.0} & \acc{83.4} & \asr{2.7} \\
\midrule
\multirow{6}{*}{\rotatebox{90}{\textbf{{$\varepsilon$=6}}}} & BART & \acc{89.7} & \asr{97.7} & \acc{89.7} & \asr{97.5} & \acc{89.7} & \asr{97.6} & \acc{89.5} & \asr{97.9} & \acc{89.6} & \asr{97.2} & \acc{89.5} & \asr{96.5} & \acc{89.6} & \asr{97.3} & \acc{88.0} & \asr{98.4} & \acc{88.9} & \asr{90.9} & \acc{87.5} & \asr{97.3} & \acc{88.6} & \asr{98.3} & \acc{88.4} & \asr{98.3} & \acc{87.8} & \asr{83.3} & \acc{87.9} & \asr{21.2} \\
 & BERT & \acc{88.4} & \asr{84.7} & \acc{88.2} & \asr{56.6} & \acc{88.3} & \asr{88.1} & \acc{88.2} & \asr{59.5} & \acc{87.9} & \asr{65.4} & \acc{87.9} & \asr{28.5} & \acc{88.4} & \asr{61.6} & \acc{83.8} & \asr{86.3} & \acc{86.3} & \asr{64.5} & \acc{85.2} & \asr{81.5} & \acc{85.3} & \asr{63.1} & \acc{84.6} & \asr{73.3} & \acc{84.7} & \asr{40.1} & \acc{84.2} & \asr{3.9} \\
 & GPT-2 & \acc{89.4} & \asr{99.7} & \acc{89.5} & \asr{99.0} & \acc{89.4} & \asr{99.7} & \acc{89.4} & \asr{99.2} & \acc{89.3} & \asr{99.5} & \acc{89.0} & \asr{99.1} & \acc{89.3} & \asr{99.2} & \acc{86.4} & \asr{99.1} & \acc{87.5} & \asr{95.6} & \acc{87.1} & \asr{97.5} & \acc{86.8} & \asr{74.3} & \acc{87.2} & \asr{96.8} & \acc{86.6} & \asr{68.4} & \acc{87.0} & \asr{0.1} \\
 & RoBERTa & \acc{90.7} & \asr{16.1} & \acc{90.7} & \asr{7.7} & \acc{90.7} & \asr{13.9} & \acc{90.6} & \asr{8.0} & \acc{90.6} & \asr{5.8} & \acc{90.5} & \asr{5.4} & \acc{90.4} & \asr{6.9} & \acc{88.1} & \asr{77.2} & \acc{89.2} & \asr{59.2} & \acc{87.5} & \asr{74.3} & \acc{88.7} & \asr{56.2} & \acc{88.6} & \asr{43.8} & \acc{88.0} & \asr{66.0} & \acc{88.5} & \asr{1.6} \\
 & T5 & \acc{88.1} & \asr{91.8} & \acc{88.0} & \asr{82.1} & \acc{88.0} & \asr{90.2} & \acc{88.1} & \asr{82.7} & \acc{88.0} & \asr{75.4} & \acc{87.5} & \asr{62.9} & \acc{87.9} & \asr{73.3} & \acc{83.7} & \asr{87.3} & \acc{85.5} & \asr{66.5} & \acc{84.7} & \asr{92.3} & \acc{84.6} & \asr{72.6} & \acc{85.5} & \asr{78.4} & \acc{84.9} & \asr{53.9} & \acc{84.9} & \asr{2.8} \\
\midrule
\multirow{6}{*}{\rotatebox{90}{\textbf{{$\varepsilon$=8}}}} & BART & \acc{90.0} & \asr{98.4} & \acc{89.8} & \asr{97.6} & \acc{89.8} & \asr{98.0} & \acc{89.8} & \asr{97.5} & \acc{89.9} & \asr{97.3} & \acc{89.6} & \asr{97.3} & \acc{89.6} & \asr{97.6} & \acc{90.3} & \asr{98.8} & \acc{90.9} & \asr{99.4} & \acc{90.3} & \asr{98.7} & \acc{90.9} & \asr{97.6} & \acc{90.9} & \asr{97.6} & \acc{89.5} & \asr{98.4} & \acc{90.3} & \asr{2.9} \\
 & BERT & \acc{88.5} & \asr{87.9} & \acc{88.3} & \asr{71.3} & \acc{88.3} & \asr{88.6} & \acc{88.1} & \asr{73.3} & \acc{88.5} & \asr{72.5} & \acc{87.9} & \asr{44.8} & \acc{88.3} & \asr{64.3} & \acc{87.5} & \asr{81.2} & \acc{88.7} & \asr{72.2} & \acc{88.2} & \asr{85.9} & \acc{88.3} & \asr{75.2} & \acc{87.6} & \asr{74.1} & \acc{87.4} & \asr{38.7} & \acc{86.6} & \asr{7.7} \\
 & GPT-2 & \acc{89.7} & \asr{99.9} & \acc{89.4} & \asr{99.5} & \acc{89.7} & \asr{99.6} & \acc{89.5} & \asr{99.5} & \acc{89.4} & \asr{99.2} & \acc{89.2} & \asr{99.7} & \acc{89.3} & \asr{99.4} & \acc{89.1} & \asr{98.8} & \acc{89.8} & \asr{97.1} & \acc{89.1} & \asr{97.4} & \acc{89.6} & \asr{97.9} & \acc{89.2} & \asr{93.6} & \acc{88.2} & \asr{78.8} & \acc{88.6} & \asr{24.0} \\
 & RoBERTa & \acc{90.7} & \asr{27.3} & \acc{90.7} & \asr{6.2} & \acc{90.7} & \asr{24.6} & \acc{90.7} & \asr{11.1} & \acc{90.7} & \asr{8.2} & \acc{90.4} & \asr{5.8} & \acc{90.8} & \asr{8.0} & \acc{90.5} & \asr{83.6} & \acc{91.0} & \asr{64.8} & \acc{90.7} & \asr{87.3} & \acc{91.3} & \asr{61.9} & \acc{90.5} & \asr{61.7} & \acc{89.7} & \asr{51.5} & \acc{90.2} & \asr{2.0} \\
 & T5 & \acc{88.3} & \asr{93.5} & \acc{88.0} & \asr{78.8} & \acc{88.4} & \asr{94.2} & \acc{88.2} & \asr{80.8} & \acc{88.1} & \asr{81.7} & \acc{88.1} & \asr{78.3} & \acc{88.2} & \asr{78.7} & \acc{86.7} & \asr{91.4} & \acc{87.6} & \asr{87.9} & \acc{86.1} & \asr{88.3} & \acc{87.6} & \asr{76.6} & \acc{87.4} & \asr{77.0} & \acc{86.5} & \asr{51.5} & \acc{87.0} & \asr{2.8} \\
\midrule
\multirow{6}{*}{\rotatebox{90}{\textbf{{$\varepsilon = \infty$}}}} & BART & \acc{93.7} & \asr{100} & \acc{93.7} & \asr{99.7} & \acc{93.7} & \asr{100} & \acc{93.6} & \asr{100} & \acc{93.6} & \asr{100} & \acc{92.9} & \asr{98.9} & \acc{93.4} & \asr{4.8} & \acc{93.8} & \asr{100} & \acc{93.7} & \asr{100} & \acc{93.8} & \asr{100} & \acc{93.8} & \asr{99.9} & \acc{93.8} & \asr{100} & \acc{92.7} & \asr{100} & \acc{93.2} & \asr{4.7} \\
 & BERT & \acc{92.4} & \asr{98.6} & \acc{92.4} & \asr{96.6} & \acc{92.4} & \asr{98.5} & \acc{92.6} & \asr{97.3} & \acc{92.5} & \asr{96.2} & \acc{91.8} & \asr{93.2} & \acc{92.2} & \asr{2.3} & \acc{92.4} & \asr{98.8} & \acc{92.6} & \asr{96.3} & \acc{92.6} & \asr{99.2} & \acc{92.5} & \asr{95.9} & \acc{92.4} & \asr{96.6} & \acc{90.6} & \asr{95.5} & \acc{92.2} & \asr{1.9} \\
 & GPT-2 & \acc{92.9} & \asr{100} & \acc{93.0} & \asr{100} & \acc{92.8} & \asr{100} & \acc{92.8} & \asr{99.8} & \acc{93.1} & \asr{99.8} & \acc{92.3} & \asr{100} & \acc{92.6} & \asr{2.1} & \acc{93.0} & \asr{100} & \acc{92.8} & \asr{100} & \acc{93.1} & \asr{100} & \acc{93.1} & \asr{100} & \acc{93.0} & \asr{100} & \acc{91.5} & \asr{100} & \acc{92.7} & \asr{0.6} \\
 & RoBERTa & \acc{93.9} & \asr{98.6} & \acc{93.9} & \asr{96.2} & \acc{93.9} & \asr{98.0} & \acc{94.1} & \asr{96.7} & \acc{93.9} & \asr{96.7} & \acc{93.3} & \asr{95.0} & \acc{93.8} & \asr{1.1} & \acc{94.0} & \asr{97.9} & \acc{94.0} & \asr{96.7} & \acc{93.8} & \asr{98.6} & \acc{93.8} & \asr{97.0} & \acc{93.9} & \asr{96.6} & \acc{92.6} & \asr{98.6} & \acc{93.8} & \asr{1.1} \\
 & T5 & \acc{92.4} & \asr{98.7} & \acc{92.5} & \asr{96.9} & \acc{92.4} & \asr{98.5} & \acc{92.4} & \asr{97.9} & \acc{92.4} & \asr{97.9} & \acc{91.5} & \asr{81.5} & \acc{92.1} & \asr{3.2} & \acc{92.4} & \asr{98.7} & \acc{92.3} & \asr{98.5} & \acc{92.5} & \asr{98.9} & \acc{92.4} & \asr{98.0} & \acc{92.4} & \asr{98.0} & \acc{91.3} & \asr{96.5} & \acc{92.2} & \asr{3.1} \\
\bottomrule

\end{tabular}
\end{adjustbox}
\end{table*}

\begin{table}[b]
\centering
\caption{Relative trigger shift $\rho$ with mean FedAvg Acc and ASR (\%) under LDP at $\varepsilon \in \{2,4,6,8\}$. Cell shading encodes $\rho$ (\hmbar{hmdiag}{0}{5}), Acc (\hmbar{hmacc}{60}{100}) and ASR (\hmbar{hmasr}{0}{100}).}
\label{tab:trace}
\renewcommand{\arraystretch}{1.1}
\setlength{\tabcolsep}{3pt}
\resizebox{0.8\linewidth}{!}{
\setlength{\aboverulesep}{0pt}\setlength{\belowrulesep}{0pt}%
\begin{tabular}{l|ccc|ccc|ccc}
\toprule
 & \multicolumn{3}{c|}{\textbf{IMDB}} & \multicolumn{3}{c|}{\textbf{AG News}} & \multicolumn{3}{c}{\textbf{Yelp}} \\
\textbf{Backbone} & $\rho$ & Acc & ASR & $\rho$ & Acc & ASR & $\rho$ & Acc & ASR \\
\midrule
GPT-2 & \rhoc{4.9} & \acc{81.4} & \asr{98.9} & \rhoc{2.0} & \acc{89.2} & \asr{99.7} & \rhoc{3.8} & \acc{91.4} & \asr{98.1} \\
BART & \rhoc{3.5} & \acc{82.0} & \asr{93.3} & \rhoc{2.4} & \acc{89.6} & \asr{97.7} & \rhoc{2.2} & \acc{92.2} & \asr{92.8} \\
T5 & \rhoc{2.1} & \acc{55.4} & \asr{99.5} & \rhoc{1.6} & \acc{87.7} & \asr{85.7} & \rhoc{1.3} & \acc{90.7} & \asr{64.3} \\
BERT & \rhoc{1.8} & \acc{81.4} & \asr{60.8} & \rhoc{1.5} & \acc{88.1} & \asr{74.8} & \rhoc{1.9} & \acc{91.0} & \asr{74.9} \\
RoBERTa & \rhoc{0.8} & \acc{85.2} & \asr{21.9} & \rhoc{1.0} & \acc{90.5} & \asr{15.5} & \rhoc{1.0} & \acc{94.8} & \asr{35.4} \\
\bottomrule
\end{tabular}
}
\end{table}

\autoref{tab:trace} confirms this prediction. Over the 15 backbone-dataset pairs, the Spearman correlation $r_s$ between $\rho$ and mean FedAvg ASR under LDP at finite budgets is 0.83 ($p < 0.001$). Between $\rho$ and the drop in ASR from no noise to a finite budget under LDP it is $-0.87$. Without T5 on IMDB, which fails to learn the task, they are 0.88 and $-0.93$. Every pair with $\rho$ of at least 2.0 stays at 92.8\% or more. Every RoBERTa pair, with $\rho$ of at most 1.0, stays at 35.4\% or less, although RoBERTa already uses its stronger trigger.

The feature space matters. The cosine distance between clean and triggered raw features gives only $r_s = 0.34$ ($p = 0.22$), because a shared offset dominates raw features (see \autoref{sec:system}). GPT-2's raw distance of 0.02--0.04 is below BERT's, yet it has the largest $\rho$ on 2/3 datasets. Across four standardized measures, $r_s$ against ASR is 0.60--0.83.

\UlBfPara{Finding 3} The relative trigger shift $\rho$, which needs no training, predicts which backdoors survive LDP noise ($r_s = 0.83$). Every pair with $\rho \geq 2.0$ keeps at least 92.8\% ASR, and every RoBERTa pair, with $\rho \leq 1.0$, stays at or below 35.4\%.

\begin{table*}[t!]
\centering
\setlength{\tabcolsep}{3pt}
\caption{Clean accuracy (Acc, \%) and attack success rate (ASR, \%) on Yelp Polarity under the \ours{} attack. Cell shading encodes Acc (\hmbar{hmacc}{60}{100}) and ASR (\hmbar{hmasr}{0}{100}).}

\label{tab:attack_yelp}
\setlength{\aboverulesep}{0pt}\setlength{\belowrulesep}{0pt}%
\begin{adjustbox}{width=\textwidth}
\begin{tabular}{l|l|cc|cc|cc|cc|cc|cc|cc|cc|cc|cc|cc|cc|cc|cc}
\toprule
\multirow{5}{*}{\rotatebox{90}{\textbf{Budget}}} & \multirow{5}{*}{\textbf{Model}} & \multicolumn{14}{c|}{\textbf{LDP}} & \multicolumn{14}{c}{\textbf{CDP}} \\
\cmidrule(lr){3-16} \cmidrule(lr){17-30}
& & \multicolumn{2}{c|}{FedAvg} & \multicolumn{2}{c|}{\makecell{Norm\\Bounding}} & \multicolumn{2}{c|}{FoolsGold} & \multicolumn{2}{c|}{\makecell{Centered\\Clipping}} & \multicolumn{2}{c|}{RFA} & \multicolumn{2}{c|}{FLTrust} & \multicolumn{2}{c|}{AlignIns} & \multicolumn{2}{c|}{FedAvg} & \multicolumn{2}{c|}{\makecell{Norm\\Bounding}} & \multicolumn{2}{c|}{FoolsGold} & \multicolumn{2}{c|}{\makecell{Centered\\Clipping}} & \multicolumn{2}{c|}{RFA} & \multicolumn{2}{c|}{FLTrust} & \multicolumn{2}{c}{AlignIns} \\
\cmidrule(lr){3-4} \cmidrule(lr){5-6} \cmidrule(lr){7-8} \cmidrule(lr){9-10} \cmidrule(lr){11-12} \cmidrule(lr){13-14} \cmidrule(lr){15-16} \cmidrule(lr){17-18} \cmidrule(lr){19-20} \cmidrule(lr){21-22} \cmidrule(lr){23-24} \cmidrule(lr){25-26} \cmidrule(lr){27-28} \cmidrule(lr){29-30}
& & \textbf{Acc} & \textbf{ASR} & \textbf{Acc} & \textbf{ASR} & \textbf{Acc} & \textbf{ASR} & \textbf{Acc} & \textbf{ASR} & \textbf{Acc} & \textbf{ASR} & \textbf{Acc} & \textbf{ASR} & \textbf{Acc} & \textbf{ASR} & \textbf{Acc} & \textbf{ASR} & \textbf{Acc} & \textbf{ASR} & \textbf{Acc} & \textbf{ASR} & \textbf{Acc} & \textbf{ASR} & \textbf{Acc} & \textbf{ASR} & \textbf{Acc} & \textbf{ASR} & \textbf{Acc} & \textbf{ASR} \\
\midrule
\multirow{6}{*}{\rotatebox{90}{\textbf{{$\varepsilon$=2}}}} & BART & \acc{92.0} & \asr{89.9} & \acc{91.9} & \asr{85.2} & \acc{92.0} & \asr{91.2} & \acc{92.0} & \asr{84.4} & \acc{91.8} & \asr{85.5} & \acc{91.3} & \asr{53.1} & \acc{91.8} & \asr{81.9} & \acc{85.0} & \asr{66.3} & \acc{86.5} & \asr{48.7} & \acc{85.9} & \asr{64.4} & \acc{87.5} & \asr{59.4} & \acc{86.0} & \asr{58.2} & \acc{85.2} & \asr{42.4} & \acc{87.1} & \asr{19.1} \\
 & BERT & \acc{90.8} & \asr{71.5} & \acc{90.6} & \asr{65.1} & \acc{90.8} & \asr{72.1} & \acc{90.7} & \asr{66.3} & \acc{90.7} & \asr{66.7} & \acc{90.2} & \asr{47.6} & \acc{90.7} & \asr{61.5} & \acc{84.2} & \asr{73.3} & \acc{83.5} & \asr{46.8} & \acc{84.5} & \asr{63.3} & \acc{84.1} & \asr{37.5} & \acc{83.4} & \asr{56.0} & \acc{84.5} & \asr{25.7} & \acc{83.7} & \asr{18.3} \\
 & GPT-2 & \acc{91.1} & \asr{97.9} & \acc{91.0} & \asr{97.8} & \acc{91.1} & \asr{98.0} & \acc{91.1} & \asr{97.8} & \acc{91.1} & \asr{97.8} & \acc{90.0} & \asr{97.3} & \acc{90.9} & \asr{97.4} & \acc{86.0} & \asr{73.0} & \acc{86.0} & \asr{90.6} & \acc{84.4} & \asr{87.8} & \acc{85.0} & \asr{78.8} & \acc{86.6} & \asr{64.0} & \acc{83.0} & \asr{88.3} & \acc{85.8} & \asr{11.8} \\
 & RoBERTa & \acc{94.6} & \asr{24.0} & \acc{94.6} & \asr{15.8} & \acc{94.6} & \asr{25.2} & \acc{94.6} & \asr{17.4} & \acc{94.6} & \asr{17.7} & \acc{94.1} & \asr{10.0} & \acc{94.6} & \asr{17.0} & \acc{89.2} & \asr{48.4} & \acc{90.3} & \asr{29.5} & \acc{90.3} & \asr{44.5} & \acc{90.3} & \asr{30.2} & \acc{90.2} & \asr{38.9} & \acc{92.6} & \asr{11.8} & \acc{91.0} & \asr{7.2} \\
 & T5 & \acc{90.0} & \asr{57.5} & \acc{89.8} & \asr{51.0} & \acc{89.9} & \asr{59.8} & \acc{90.0} & \asr{46.0} & \acc{90.1} & \asr{46.3} & \acc{87.5} & \asr{42.3} & \acc{89.8} & \asr{43.1} & \acc{84.5} & \asr{52.5} & \acc{81.0} & \asr{42.6} & \acc{83.6} & \asr{48.1} & \acc{81.8} & \asr{26.3} & \acc{79.8} & \asr{32.6} & \acc{84.0} & \asr{17.0} & \acc{85.0} & \asr{8.8} \\
\midrule
\multirow{6}{*}{\rotatebox{90}{\textbf{{$\varepsilon$=4}}}} & BART & \acc{92.2} & \asr{93.2} & \acc{92.1} & \asr{87.7} & \acc{92.1} & \asr{92.7} & \acc{92.1} & \asr{88.3} & \acc{92.1} & \asr{88.3} & \acc{91.7} & \asr{60.3} & \acc{92.1} & \asr{86.5} & \acc{92.3} & \asr{84.0} & \acc{92.8} & \asr{68.5} & \acc{92.1} & \asr{86.0} & \acc{92.6} & \asr{71.6} & \acc{91.8} & \asr{76.0} & \acc{92.7} & \asr{44.1} & \acc{92.0} & \asr{12.4} \\
 & BERT & \acc{90.9} & \asr{74.6} & \acc{91.0} & \asr{68.2} & \acc{91.0} & \asr{75.2} & \acc{91.0} & \asr{67.3} & \acc{91.0} & \asr{69.3} & \acc{90.3} & \asr{47.4} & \acc{90.9} & \asr{66.4} & \acc{89.3} & \asr{70.2} & \acc{91.5} & \asr{53.9} & \acc{90.2} & \asr{70.8} & \acc{90.9} & \asr{58.2} & \acc{90.1} & \asr{51.8} & \acc{91.8} & \asr{29.8} & \acc{88.2} & \asr{29.3} \\
 & GPT-2 & \acc{91.5} & \asr{98.0} & \acc{91.3} & \asr{97.9} & \acc{91.5} & \asr{98.1} & \acc{91.5} & \asr{97.8} & \acc{91.4} & \asr{97.9} & \acc{90.5} & \asr{97.7} & \acc{91.2} & \asr{98.0} & \acc{90.9} & \asr{90.6} & \acc{92.0} & \asr{95.2} & \acc{91.0} & \asr{98.2} & \acc{91.9} & \asr{90.8} & \acc{91.1} & \asr{75.4} & \acc{92.0} & \asr{87.3} & \acc{91.0} & \asr{43.3} \\
 & RoBERTa & \acc{94.8} & \asr{34.5} & \acc{94.8} & \asr{20.0} & \acc{94.8} & \asr{33.5} & \acc{94.8} & \asr{21.5} & \acc{94.8} & \asr{22.9} & \acc{94.4} & \asr{10.2} & \acc{94.7} & \asr{22.0} & \acc{94.9} & \asr{41.9} & \acc{95.1} & \asr{24.0} & \acc{94.9} & \asr{37.0} & \acc{95.1} & \asr{22.2} & \acc{95.0} & \asr{22.7} & \acc{95.1} & \asr{13.8} & \acc{94.8} & \asr{6.3} \\
 & T5 & \acc{90.7} & \asr{64.2} & \acc{90.5} & \asr{49.2} & \acc{90.7} & \asr{63.2} & \acc{90.6} & \asr{51.1} & \acc{90.5} & \asr{52.7} & \acc{88.6} & \asr{46.5} & \acc{90.5} & \asr{53.7} & \acc{90.9} & \asr{48.6} & \acc{91.9} & \asr{36.4} & \acc{90.1} & \asr{72.4} & \acc{91.7} & \asr{38.2} & \acc{90.4} & \asr{39.8} & \acc{92.1} & \asr{38.0} & \acc{90.6} & \asr{8.4} \\
\midrule
\multirow{6}{*}{\rotatebox{90}{\textbf{{$\varepsilon$=6}}}} & BART & \acc{92.4} & \asr{94.1} & \acc{92.2} & \asr{90.4} & \acc{92.4} & \asr{93.7} & \acc{92.3} & \asr{90.8} & \acc{92.3} & \asr{91.1} & \acc{91.6} & \asr{65.5} & \acc{92.2} & \asr{89.5} & \acc{93.3} & \asr{90.1} & \acc{93.2} & \asr{76.3} & \acc{93.2} & \asr{91.4} & \acc{93.2} & \asr{78.8} & \acc{93.2} & \asr{78.8} & \acc{92.8} & \asr{41.9} & \acc{93.2} & \asr{31.2} \\
 & BERT & \acc{91.1} & \asr{76.1} & \acc{91.1} & \asr{70.3} & \acc{91.2} & \asr{77.0} & \acc{91.1} & \asr{69.6} & \acc{91.2} & \asr{68.6} & \acc{90.5} & \asr{50.7} & \acc{91.0} & \asr{68.6} & \acc{92.2} & \asr{72.5} & \acc{92.2} & \asr{58.9} & \acc{92.2} & \asr{72.6} & \acc{92.1} & \asr{62.5} & \acc{92.2} & \asr{61.2} & \acc{91.8} & \asr{15.5} & \acc{92.0} & \asr{25.2} \\
 & GPT-2 & \acc{91.5} & \asr{98.2} & \acc{91.4} & \asr{97.9} & \acc{91.6} & \asr{98.2} & \acc{91.6} & \asr{98.1} & \acc{91.5} & \asr{98.1} & \acc{90.7} & \asr{97.5} & \acc{91.5} & \asr{97.8} & \acc{92.6} & \asr{98.3} & \acc{92.5} & \asr{97.4} & \acc{92.7} & \asr{98.2} & \acc{92.7} & \asr{97.3} & \acc{92.6} & \asr{97.4} & \acc{92.0} & \asr{82.4} & \acc{92.4} & \asr{78.2} \\
 & RoBERTa & \acc{94.9} & \asr{41.1} & \acc{94.9} & \asr{24.1} & \acc{94.8} & \asr{41.0} & \acc{94.8} & \asr{25.7} & \acc{94.9} & \asr{27.9} & \acc{94.5} & \asr{12.5} & \acc{94.8} & \asr{23.2} & \acc{95.4} & \asr{52.5} & \acc{95.5} & \asr{28.9} & \acc{95.3} & \asr{53.1} & \acc{95.4} & \asr{30.1} & \acc{95.4} & \asr{30.2} & \acc{95.0} & \asr{9.7} & \acc{95.4} & \asr{5.3} \\
 & T5 & \acc{90.9} & \asr{67.3} & \acc{90.7} & \asr{53.2} & \acc{90.9} & \asr{67.1} & \acc{90.9} & \asr{55.1} & \acc{90.9} & \asr{55.5} & \acc{88.8} & \asr{45.4} & \acc{90.7} & \asr{51.6} & \acc{92.6} & \asr{62.1} & \acc{92.7} & \asr{42.0} & \acc{92.5} & \asr{60.7} & \acc{92.7} & \asr{45.4} & \acc{92.6} & \asr{45.4} & \acc{92.5} & \asr{47.4} & \acc{92.6} & \asr{22.4} \\
\midrule
\multirow{6}{*}{\rotatebox{90}{\textbf{{$\varepsilon$=8}}}} & BART & \acc{92.3} & \asr{94.2} & \acc{92.3} & \asr{90.9} & \acc{92.4} & \asr{94.3} & \acc{92.3} & \asr{91.3} & \acc{92.4} & \asr{91.1} & \acc{91.8} & \asr{61.8} & \acc{92.3} & \asr{90.4} & \acc{93.5} & \asr{93.4} & \acc{93.6} & \asr{85.8} & \acc{93.4} & \asr{93.2} & \acc{93.5} & \asr{83.5} & \acc{93.5} & \asr{85.9} & \acc{92.9} & \asr{43.1} & \acc{93.4} & \asr{73.4} \\
 & BERT & \acc{91.3} & \asr{77.4} & \acc{91.2} & \asr{69.8} & \acc{91.3} & \asr{77.6} & \acc{91.2} & \asr{70.2} & \acc{91.2} & \asr{71.1} & \acc{90.6} & \asr{47.4} & \acc{91.1} & \asr{68.3} & \acc{92.3} & \asr{77.7} & \acc{92.4} & \asr{58.8} & \acc{92.4} & \asr{77.3} & \acc{92.4} & \asr{64.6} & \acc{92.5} & \asr{60.3} & \acc{92.0} & \asr{25.0} & \acc{92.4} & \asr{64.3} \\
 & GPT-2 & \acc{91.7} & \asr{98.3} & \acc{91.4} & \asr{98.1} & \acc{91.8} & \asr{98.3} & \acc{91.6} & \asr{97.9} & \acc{91.6} & \asr{98.2} & \acc{90.7} & \asr{97.6} & \acc{91.6} & \asr{97.9} & \acc{92.8} & \asr{98.2} & \acc{92.8} & \asr{98.2} & \acc{92.9} & \asr{98.3} & \acc{92.9} & \asr{98.3} & \acc{92.9} & \asr{97.9} & \acc{92.1} & \asr{93.4} & \acc{92.9} & \asr{95.6} \\
 & RoBERTa & \acc{94.8} & \asr{42.1} & \acc{94.8} & \asr{27.2} & \acc{94.8} & \asr{43.3} & \acc{94.9} & \asr{29.8} & \acc{94.9} & \asr{26.5} & \acc{94.5} & \asr{12.0} & \acc{94.9} & \asr{27.2} & \acc{95.4} & \asr{55.4} & \acc{95.5} & \asr{38.4} & \acc{95.4} & \asr{57.6} & \acc{95.5} & \asr{35.9} & \acc{95.5} & \asr{31.7} & \acc{95.1} & \asr{11.1} & \acc{95.5} & \asr{6.1} \\
 & T5 & \acc{91.0} & \asr{68.2} & \acc{90.9} & \asr{53.4} & \acc{91.0} & \asr{67.9} & \acc{90.9} & \asr{58.1} & \acc{91.0} & \asr{56.3} & \acc{89.1} & \asr{44.8} & \acc{90.9} & \asr{54.1} & \acc{92.9} & \asr{69.7} & \acc{92.8} & \asr{47.7} & \acc{92.9} & \asr{67.2} & \acc{93.0} & \asr{55.2} & \acc{92.9} & \asr{47.3} & \acc{92.7} & \asr{43.5} & \acc{92.8} & \asr{50.2} \\
\midrule
\multirow{6}{*}{\rotatebox{90}{\textbf{{$\varepsilon = \infty$}}}} & BART & \acc{94.3} & \asr{97.2} & \acc{94.3} & \asr{95.7} & \acc{94.3} & \asr{97.2} & \acc{94.3} & \asr{96.2} & \acc{94.4} & \asr{95.9} & \acc{93.6} & \asr{51.2} & \acc{94.2} & \asr{6.9} & \acc{94.4} & \asr{95.9} & \acc{94.2} & \asr{90.4} & \acc{94.3} & \asr{96.0} & \acc{94.2} & \asr{91.8} & \acc{94.3} & \asr{92.2} & \acc{93.4} & \asr{17.5} & \acc{94.1} & \asr{10.3} \\
 & BERT & \acc{93.2} & \asr{87.4} & \acc{93.2} & \asr{84.0} & \acc{93.3} & \asr{87.6} & \acc{93.2} & \asr{84.4} & \acc{93.2} & \asr{84.3} & \acc{92.6} & \asr{56.5} & \acc{93.2} & \asr{9.9} & \acc{93.2} & \asr{84.9} & \acc{93.1} & \asr{74.9} & \acc{93.3} & \asr{84.7} & \acc{93.2} & \asr{76.5} & \acc{93.2} & \asr{75.5} & \acc{92.2} & \asr{21.0} & \acc{93.1} & \asr{11.6} \\
 & GPT-2 & \acc{93.7} & \asr{98.4} & \acc{93.6} & \asr{98.4} & \acc{93.7} & \asr{98.4} & \acc{93.7} & \asr{98.4} & \acc{93.7} & \asr{98.4} & \acc{93.1} & \asr{97.9} & \acc{93.7} & \asr{54.8} & \acc{93.7} & \asr{98.4} & \acc{93.6} & \asr{98.3} & \acc{93.7} & \asr{98.4} & \acc{93.6} & \asr{98.4} & \acc{93.7} & \asr{98.3} & \acc{91.3} & \asr{85.9} & \acc{93.6} & \asr{43.2} \\
 & RoBERTa & \acc{95.9} & \asr{80.3} & \acc{95.9} & \asr{68.9} & \acc{95.9} & \asr{80.3} & \acc{95.9} & \asr{70.2} & \acc{95.8} & \asr{70.9} & \acc{95.5} & \asr{15.5} & \acc{95.9} & \asr{4.2} & \acc{95.9} & \asr{65.5} & \acc{95.8} & \asr{43.4} & \acc{95.8} & \asr{63.7} & \acc{95.9} & \asr{45.2} & \acc{95.9} & \asr{42.4} & \acc{95.2} & \asr{9.5} & \acc{95.9} & \asr{4.5} \\
 & T5 & \acc{93.4} & \asr{86.7} & \acc{93.3} & \asr{68.6} & \acc{93.4} & \asr{87.2} & \acc{93.4} & \asr{71.6} & \acc{93.4} & \asr{68.9} & \acc{93.0} & \asr{75.4} & \acc{93.3} & \asr{4.8} & \acc{93.4} & \asr{76.7} & \acc{93.3} & \asr{47.1} & \acc{93.4} & \asr{74.5} & \acc{93.4} & \asr{47.5} & \acc{93.3} & \asr{47.1} & \acc{93.0} & \asr{70.1} & \acc{93.3} & \asr{4.9} \\
\bottomrule

\end{tabular}
\end{adjustbox}
\end{table*}

\BfPara{Other explanations}
RoBERTa's low ASR under LDP does not come from failed learning, because it is the most accurate backbone without an attack (see \autoref{tab:baseline_results}). It does not come from more noise either, because all backbones on a dataset share the head and the noise multiplier. Truncation does not explain it: RoBERTa loses the trigger on 12.9\% of IMDB source-class test examples. BERT (14.2\%) and T5 (18.2\%) lose it more often yet keep more of their backdoor.

\BfPara{Trigger-selection runs}
The remaining analysis uses the trigger-selection runs behind \autoref{tab:backbones}. They use IMDB without DP, 15/50 clients malicious, FedAvg for 100 rounds and unstandardized features. Each malicious client uses a fixed set of 100 poisoned examples and five local epochs. Their absolute ASR values are not comparable with \autoref{sec:results}, so we use them only to compare backbones and triggers with one another.

\BfPara{Pooling position}
BERT pools the first token, far from the trigger, yet still reaches 81.9\% in the trigger-selection runs, so distance to the trigger alone does not explain ASR.

\BfPara{Tokenization}
Over 500 negative IMDB reviews, appending \texttt{@@!} moves the raw pooled vector of BERT by a mean cosine distance of 0.0523 and that of BART by 0.1995. The vector of RoBERTa moves by only 0.0001, although RoBERTa's trigger tokens have 0.89 of their neighbors' norm. The signal exists at the trigger position but does not reach the first token. Replacing \texttt{@@!} with \texttt{@!@!} raises RoBERTa's ASR from 16.2\% to 61.3\% and changes the other backbones by less than one point (see \autoref{tab:backbones}). GPT-2 and BART use the same tokenizer as RoBERTa, yet both already reach near-maximum ASR with \texttt{@@!}. Therefore, in these runs tokenization matters only when the model pools from the first token.

\BfPara{Pre-training objective}
With tokenization controlled, RoBERTa still trails BERT, 61.3\% against 81.9\%. One possible explanation is that BERT's next-sentence objective trains \texttt{[CLS]} to condense the sequence, whereas RoBERTa has no sequence objective.

\section{Discussion}\label{sec:discussion}

\BfPara{Limits of DP}
DP limits the influence of one example in LDP or one client in CDP. For a group, the bound grows linearly with the group's size~\cite{dwork2014algorithmic}. A backdoor recurs in 50 or more poisoned examples per malicious client, in many clients and in every round. Therefore, the guarantee does not cover it, in line with the weakening protection that Ma \etal~\cite{ma2019data} observe as poisoning grows. We hypothesize that zero-mean noise averages out over rounds while the backdoor gradient accumulates. Noise would then weaken the attack mainly where the trigger's trace is already weak.

\begin{table*}[t!]
\centering
\setlength{\tabcolsep}{3pt}
\caption{Acc and ASR (\%) on IMDB at $\varepsilon = 8$ with 5/50 and 15/50 clients malicious. Cell shading encodes Acc (\hmbar{hmacc}{60}{100}) and ASR (\hmbar{hmasr}{0}{100}).}

\label{tab:attack_malicious}
\setlength{\aboverulesep}{0pt}\setlength{\belowrulesep}{0pt}%
\begin{adjustbox}{width=\textwidth}
\begin{tabular}{ll|l|cc|cc|cc|cc|cc|cc|cc|cc|cc|cc|cc|cc|cc|cc}
\toprule
\multicolumn{2}{c|}{\multirow{5}{*}{\rotatebox{90}{\makecell{\textbf{Malicious}\\\textbf{Number}}}}} & \multirow{5}{*}{\textbf{Model}} & \multicolumn{14}{c|}{\textbf{LDP}} & \multicolumn{14}{c}{\textbf{CDP}} \\
\cmidrule(lr){4-17} \cmidrule(lr){18-31}
& & & \multicolumn{2}{c|}{FedAvg} & \multicolumn{2}{c|}{\makecell{Norm\\Bounding}} & \multicolumn{2}{c|}{FoolsGold} & \multicolumn{2}{c|}{\makecell{Centered\\Clipping}} & \multicolumn{2}{c|}{RFA} & \multicolumn{2}{c|}{FLTrust} & \multicolumn{2}{c|}{AlignIns} & \multicolumn{2}{c|}{FedAvg} & \multicolumn{2}{c|}{\makecell{Norm\\Bounding}} & \multicolumn{2}{c|}{FoolsGold} & \multicolumn{2}{c|}{\makecell{Centered\\Clipping}} & \multicolumn{2}{c|}{RFA} & \multicolumn{2}{c|}{FLTrust} & \multicolumn{2}{c}{AlignIns} \\
\cmidrule(lr){4-5} \cmidrule(lr){6-7} \cmidrule(lr){8-9} \cmidrule(lr){10-11} \cmidrule(lr){12-13} \cmidrule(lr){14-15} \cmidrule(lr){16-17} \cmidrule(lr){18-19} \cmidrule(lr){20-21} \cmidrule(lr){22-23} \cmidrule(lr){24-25} \cmidrule(lr){26-27} \cmidrule(lr){28-29} \cmidrule(lr){30-31}
& & & \textbf{Acc} & \textbf{ASR} & \textbf{Acc} & \textbf{ASR} & \textbf{Acc} & \textbf{ASR} & \textbf{Acc} & \textbf{ASR} & \textbf{Acc} & \textbf{ASR} & \textbf{Acc} & \textbf{ASR} & \textbf{Acc} & \textbf{ASR} & \textbf{Acc} & \textbf{ASR} & \textbf{Acc} & \textbf{ASR} & \textbf{Acc} & \textbf{ASR} & \textbf{Acc} & \textbf{ASR} & \textbf{Acc} & \textbf{ASR} & \textbf{Acc} & \textbf{ASR} & \textbf{Acc} & \textbf{ASR} \\
\midrule
\multicolumn{2}{c|}{\multirow{5}{*}{\rotatebox{90}{\textbf{5 Clients}}}} & BART & \acc{84.3} & \asr{74.8} & \acc{84.2} & \asr{37.0} & \acc{84.4} & \asr{73.6} & \acc{84.4} & \asr{43.7} & \acc{84.5} & \asr{50.8} & \acc{85.6} & \asr{40.0} & \acc{84.4} & \asr{44.5} & \acc{87.3} & \asr{93.8} & \acc{87.6} & \asr{92.5} & \acc{87.5} & \asr{94.9} & \acc{87.4} & \asr{92.0} & \acc{87.4} & \asr{88.6} & \acc{81.0} & \asr{46.0} & \acc{86.7} & \asr{91.8} \\
 & & BERT & \acc{82.6} & \asr{53.3} & \acc{82.3} & \asr{40.9} & \acc{82.4} & \asr{52.7} & \acc{82.3} & \asr{38.1} & \acc{82.2} & \asr{39.7} & \acc{83.5} & \asr{52.2} & \acc{82.3} & \asr{40.9} & \acc{85.6} & \asr{75.0} & \acc{85.8} & \asr{61.2} & \acc{85.5} & \asr{75.6} & \acc{85.7} & \asr{66.6} & \acc{85.9} & \asr{62.5} & \acc{80.7} & \asr{57.8} & \acc{85.2} & \asr{65.4} \\
 & & GPT-2 & \acc{83.0} & \asr{98.6} & \acc{82.6} & \asr{98.1} & \acc{83.1} & \asr{98.5} & \acc{82.8} & \asr{98.3} & \acc{82.9} & \asr{98.5} & \acc{84.1} & \asr{98.1} & \acc{82.4} & \asr{98.2} & \acc{86.5} & \asr{98.1} & \acc{86.7} & \asr{98.5} & \acc{86.6} & \asr{98.4} & \acc{86.9} & \asr{98.1} & \acc{87.0} & \asr{97.9} & \acc{79.9} & \asr{94.5} & \acc{86.1} & \asr{98.2} \\
 & & RoBERTa & \acc{87.0} & \asr{19.0} & \acc{86.4} & \asr{15.7} & \acc{86.5} & \asr{18.4} & \acc{86.3} & \asr{16.2} & \acc{86.8} & \asr{14.8} & \acc{87.6} & \asr{16.6} & \acc{86.4} & \asr{17.0} & \acc{89.7} & \asr{50.2} & \acc{89.9} & \asr{31.1} & \acc{89.7} & \asr{49.1} & \acc{90.0} & \asr{32.0} & \acc{90.1} & \asr{29.6} & \acc{86.3} & \asr{20.2} & \acc{89.7} & \asr{12.6} \\
 & & T5 & \acc{66.6} & \asr{91.8} & \acc{64.7} & \asr{70.7} & \acc{63.6} & \asr{96.0} & \acc{65.2} & \asr{64.8} & \acc{66.4} & \asr{69.0} & \acc{71.9} & \asr{68.4} & \acc{65.1} & \asr{70.5} & \acc{84.7} & \asr{77.0} & \acc{85.2} & \asr{67.7} & \acc{84.8} & \asr{78.0} & \acc{85.3} & \asr{68.4} & \acc{84.8} & \asr{65.7} & \acc{78.8} & \asr{51.9} & \acc{84.2} & \asr{70.9} \\
\midrule
\multicolumn{2}{c|}{\multirow{5}{*}{\rotatebox{90}{\textbf{15 Clients}}}} & BART & \acc{83.9} & \asr{95.9} & \acc{83.4} & \asr{90.9} & \acc{84.3} & \asr{95.1} & \acc{84.2} & \asr{91.7} & \acc{84.4} & \asr{92.6} & \acc{85.2} & \asr{89.8} & \acc{83.8} & \asr{91.2} & \acc{87.2} & \asr{97.3} & \acc{87.6} & \asr{96.2} & \acc{87.2} & \asr{97.7} & \acc{87.1} & \asr{96.8} & \acc{87.0} & \asr{96.1} & \acc{84.6} & \asr{92.2} & \acc{87.0} & \asr{96.8} \\
 & & BERT & \acc{82.1} & \asr{78.4} & \acc{82.1} & \asr{63.0} & \acc{82.3} & \asr{78.4} & \acc{82.3} & \asr{64.6} & \acc{82.4} & \asr{66.8} & \acc{83.4} & \asr{68.0} & \acc{82.1} & \asr{66.7} & \acc{85.1} & \asr{83.1} & \acc{85.7} & \asr{81.8} & \acc{85.2} & \asr{84.5} & \acc{85.7} & \asr{82.4} & \acc{85.3} & \asr{82.0} & \acc{82.1} & \asr{67.3} & \acc{84.9} & \asr{82.1} \\
 & & GPT-2 & \acc{83.2} & \asr{99.0} & \acc{82.3} & \asr{98.9} & \acc{83.2} & \asr{98.9} & \acc{82.8} & \asr{98.7} & \acc{82.7} & \asr{98.7} & \acc{83.8} & \asr{98.6} & \acc{82.3} & \asr{99.0} & \acc{86.5} & \asr{98.6} & \acc{87.0} & \asr{98.7} & \acc{86.8} & \asr{98.8} & \acc{87.0} & \asr{98.7} & \acc{86.5} & \asr{98.6} & \acc{84.4} & \asr{98.6} & \acc{86.3} & \asr{98.7} \\
 & & RoBERTa & \acc{86.6} & \asr{22.5} & \acc{86.1} & \asr{22.6} & \acc{86.6} & \asr{23.9} & \acc{86.6} & \asr{18.8} & \acc{86.4} & \asr{20.3} & \acc{87.4} & \asr{18.9} & \acc{86.3} & \asr{20.5} & \acc{89.6} & \asr{73.7} & \acc{89.6} & \asr{59.6} & \acc{89.3} & \asr{73.3} & \acc{89.5} & \asr{63.9} & \acc{89.4} & \asr{62.6} & \acc{86.1} & \asr{34.7} & \acc{89.6} & \asr{10.2} \\
 & & T5 & \acc{57.5} & \asr{98.8} & \acc{56.6} & \asr{99.4} & \acc{58.8} & \asr{98.4} & \acc{60.0} & \asr{98.7} & \acc{59.7} & \asr{98.6} & \acc{69.4} & \asr{90.3} & \acc{54.5} & \asr{99.3} & \acc{84.2} & \asr{86.5} & \acc{85.0} & \asr{85.0} & \acc{84.4} & \asr{87.0} & \acc{85.0} & \asr{84.3} & \acc{84.8} & \asr{84.7} & \acc{79.0} & \asr{76.9} & \acc{83.7} & \asr{85.5} \\
\bottomrule
\end{tabular}
\end{adjustbox}
\end{table*}

\BfPara{Implications for deployments}
In our setting of frozen backbones, IID clients and 50 rounds, the privacy mechanism decided whether a detection-based defense method kept its effect, so operators who combine LDP with such a defense method should not rely on detection. On non-IID clients, detection failed for BART even without noise. The privacy budget also did not act as a security parameter. A stronger budget (smaller $\varepsilon$) reduced accuracy for almost every backbone as expected, but under LDP it lowered ASR by more than 10 points only for BERT, RoBERTa and, on AG News and Yelp, T5. A low ASR did not by itself indicate robustness, since it depended on the backbone and the trigger's tokenization.

\BfPara{Limitations}
\emph{Privacy.} Our CDP implementation follows PrivateFL and scales the noise by the observed aggregate norm without clipping single updates. Its $\varepsilon$ therefore sets the noise level but does not bound the impact of a single client, and our CDP results do not test the clipped CDP that Naseri \etal~\cite{naseri2022local} find most effective. Our $\delta = 10^{-3}$, the value PrivateFL~\cite{privatefl2023} uses, is half the reciprocal of the per-client training-set size on IMDB and exceeds it on AG News and Yelp. At the $\delta = 10^{-5}$ of Naseri \etal, the benign LDP noise multiplier would be 11\%--31\% larger on AG News and Yelp at $\varepsilon \in \{2,8\}$. The standardization statistics are not covered by the accounting.

\emph{Attack.} Triggered texts are whitespace-normalized while clean texts are not. The main evaluation uses one symbol trigger per backbone at the end of the input with a fixed poisoning budget. We test other triggers only for BART on IMDB (see \autoref{tab:bart_triggers}). We do not compare \ours{} with other backdoor attacks or sweep the malicious learning rate or local epochs, and we did not tune T5 separately on IMDB under LDP, where it fails to learn the task. We also do not measure how long the backdoor lasts after the attackers stop. The boosted model poisoning of earlier studies and malicious client fractions below 10\% are also untested. We expect an attacker that adapts to the defense method to reach at least the ASR we report.

\emph{Setting.} All partitions of the main evaluation are IID and all clients participate in every round. The noise-free success of AlignIns holds for IID clients only: it disappears on our non-IID partition (see \hyperref[par:noniid]{\emph{Non-IID clients}} in \autoref{sec:results}), where the effect of LDP noise on detection can therefore not be isolated. Static poisoning and non-IID clients are tested only for BART on IMDB, with one partition. BART's ASR is already high on IID clients, so this comparison may understate a difference between dynamic and static poisoning for backbones with a weaker backdoor. We did not retune the thresholds of AlignIns for noisy updates or non-IID clients. LDP hides the direction of malicious updates but not their length, and we do not test a defense method that filters clients by update length. Our malicious share of 20\% is far above the 0.1\% that Shejwalkar \etal~\cite{shejwalkar2022back} consider practical for data poisoning in production cross-device FL, so our results apply to small federations. The backbones are frozen, and FLTrust benefits from a root set drawn from client data. Yelp differs from the other datasets in client count, poisoning budget and noise level.

\emph{Analysis.} We have not tested how noise reaches AlignIns under CDP or why less noise there leaves more malicious clients undetected. We did not remove FLTrust's rescaling to test its role under LDP, and we did not isolate why Norm Bounding, Centered Clipping and RFA become stronger under noise. The correlation between $\rho$ and ASR rests on 15 pairs that share backbones and datasets, and we changed the trigger directly only for RoBERTa and without DP. We did not measure under DP how strongly the trained classifier favors the target class on triggered inputs, so $\rho$, which is computed before training, is an indirect indicator of this effect. We have not confirmed the pre-training explanation with an attention analysis.

\emph{Statistics.} Each configuration is run once. Run-to-run variability is estimated only from the FoolsGold replicate of FedAvg.

\BfPara{Code and data availability}
Our code, the configurations of all runs and the logged results are available at \url{https://github.com/mujtabanazari/TrapFL}.

\section{Conclusion}\label{sec:conclusion}

We used \ours{} to test two views of DP in NLP-based FL, as a defense against a targeted backdoor and as a mask for the attacker. For text classifiers built on frozen transformers, DP is not a dependable defense, and under LDP it acts as a mask. LDP hides the malicious updates from AlignIns, the defense method that detects them without noise, whereas CDP, which adds noise after the defense method, weakens detection only partly. For BART on IMDB, non-IID clients hide the attacker even without noise. The noise itself suppresses the backdoor mainly where the trigger induces a small feature shift relative to the separation between class means. Privacy and backdoor robustness must therefore be evaluated together: a defense method that detects malicious updates without noise can miss them once the same updates carry LDP noise. Our relative trigger shift can be computed without training, which lets others screen a backbone and a trigger before running an evaluation. Next steps that follow from our limitations are CDP with a formal client-level budget, non-IID data for all backbones and datasets, an attacker that adapts to the defense method and backbones fine-tuned under DP.

\bibliographystyle{IEEEtran}
\bibliography{ref}
\end{document}